\documentclass[aps,prx,reprint,superscriptaddress,floatfix]{revtex4-2}
\usepackage{placeins}
\usepackage{xcolor}
\definecolor{navyblue}{RGB}{0,0,128}
\usepackage[colorlinks=true, linkcolor=navyblue, urlcolor=navyblue, citecolor=navyblue]{hyperref}
\usepackage[T1]{fontenc}
\usepackage{mhchem,lmodern,graphicx,booktabs}
\usepackage[normalem]{ulem}
\newif\ifshowchanges
\showchangesfalse
\ifshowchanges
  \newcommand{\wadd}[1]{{\color{blue}#1}}
  \newcommand{\cdel}[1]{{\color{blue}\sout{#1}}}
\else
  \newcommand{\wadd}[1]{#1}
  \newcommand{\cdel}[1]{}
\fi
\newcommand{\bk}{\mathbf{k}}
\newcommand{\bp}{\mathbf{p}}
\newcommand{\bq}{\mathbf{q}}
\newcommand{\bG}{\mathbf{G}}
\newcommand{\bQ}{\mathbf{Q}}
\newcommand{\bR}{\mathbf{R}}
\newcommand{\br}{\mathbf{r}}
\newcommand{\bK}{\mathbf{K}}
\newcommand{\complexity}[1]{%
  \ifcase#1\relax
  \or $\bullet\!\circ\!\circ\!\circ\!\circ$
  \or $\bullet\!\bullet\!\circ\!\circ\!\circ$
  \or $\bullet\!\bullet\!\bullet\!\circ\!\circ$
  \or $\bullet\!\bullet\!\bullet\!\bullet\!\circ$
  \or $\bullet\!\bullet\!\bullet\!\bullet\!\bullet$
  \fi
}
\makeatletter
\def\@author@join@#1#2#3{%
  \def\@author{{#1}{#2\ss@authornote{#3}}}%
}
\protected\def\ss@authornote#1{%
  \ss@noteseparator
  \frontmatter@footnote{#1}%
  \def\ss@noteseparator{\textsuperscript{,}}%
}
\def\doauthor#1#2#3{%
  \ignorespaces#1\unskip\@listcomma
  \begingroup
    #3%
  \def\ss@notes{#2}%
  \ifx\ss@notes\@empty
    \endgroup{}{}%
  \else
    \endgroup{\comma@space}{}%
    \begingroup
      \let\ss@noteseparator\@empty
      #2%
    \endgroup
  \fi
  \space\@listand
}
\makeatother
\begin{document}
\title{SM{\it A}RT: Verifiable LLM-Agent Calculations for Interacting Electrons in Low-Dimensional Materials}

\author{Wangqian Miao}
\thanks{These authors contributed equally to this work.}
\email[Contact author:~]{wqmiao@psu.edu}
\affiliation{Department of Physics, The Pennsylvania State University, University Park, Pennsylvania 16802, USA}
\affiliation{Center for Theory of Emergent Quantum Matter,
The Pennsylvania State University, University Park, Pennsylvania 16802, USA}

\author{Mu-Yang Chen}
\thanks{These authors contributed equally to this work.}
\email[Contact author:~]{mvc6739@psu.edu}
\affiliation{Department of Physics, The Pennsylvania State University, University Park, Pennsylvania 16802, USA}

\author{Kaifa Luo}
\thanks{These authors contributed equally to this work.}
\email[Contact author:~]{kl3883@columbia.edu}
\affiliation{Department of Chemistry, Columbia University, 3000 Broadway, New York, NY 10027, USA}

\author{Yiyang Jiang}
\affiliation{Department of Physics, The Pennsylvania State University, University Park, Pennsylvania 16802, USA}

\author{Hyeonhu Bae}
\affiliation{Department of Condensed Matter Physics, Weizmann Institute of Science, Rehovot, Israel}
\affiliation{Department of Physics, The Pennsylvania State University, University Park, Pennsylvania 16802, USA}

\author{Yufei Zhao}
\affiliation{Department of Condensed Matter Physics, Weizmann Institute of Science, Rehovot, Israel}
\affiliation{Department of Physics, The Pennsylvania State University, University Park, Pennsylvania 16802, USA}

\author{Chao-Xing Liu}
\affiliation{Department of Physics, The Pennsylvania State University, University Park, Pennsylvania 16802, USA}
\affiliation{Center for Theory of Emergent Quantum Matter,
The Pennsylvania State University, University Park, Pennsylvania 16802, USA}

\author{Binghai Yan}
\affiliation{Department of Physics, The Pennsylvania State University, University Park, Pennsylvania 16802, USA}
\affiliation{Center for Theory of Emergent Quantum Matter,
The Pennsylvania State University, University Park, Pennsylvania 16802, USA}
\date{\today}
\begin{abstract}
Systematic studies of competing electronic phases often require adapting and validating numerical implementations across a diverse range of many-body Hamiltonians.
Large language model agents offer a promising route to automating these tasks, but even a calculation that runs to completion and converges may solve the wrong physical problem. 
We introduce SMART, a framework in which coding agents work from written specifications and tested numerical routines, while runtime hooks enforce physical and numerical checks and require agents to record the results for independent review. As a test case, we implement SMART for self-consistent Hartree--Fock calculations of low-dimensional materials in four numerical representations and test it with seven large language models on seven benchmark problems. Across 900 attempts on the six fixed-parameter problems, SMART increases the task success rate from 76\% to 94\% and the fraction of machine-verifiable records retained from 28\% to 93\% compared with the unguided baseline.
By automating Hartree--Fock calculations across 50 moir\'e materials with 5,884 parameter points, we identify an isolated, nearly flat Chern band with near-ideal quantum geometry in AB-stacked twisted $\text{SnSe}_2$ at $3.5^\circ$.
\end{abstract}

\maketitle

\section{Introduction}

Understanding the emergence and competition of exotic electronic phases~\cite{xu2020magnetic_topological,regnault2022flat_band_catalogue} is a central goal of condensed matter physics. Their relative stability depends sensitively on composition, atomic structure, and external conditions, motivating systematic investigations across materials and control parameters. 
Comparing interaction-driven phases across materials calls for a common computational framework, yet the degrees of freedom and interactions retained in an effective Hamiltonian are often system specific~\cite{imada2010downfolding}.
Moir\'e materials exemplify this tension. Observations of superconductivity~\cite{cao2018superconductivity} and fractional quantum anomalous Hall phases~\cite{lu2024fqah,cai2023fqah_mote2}
motivate systematic comparisons of correlated phases across different moir\'e materials as a function of twist angle and carrier density~\cite{sun2026mote2_phase_diagrams}.
Such comparisons call for a common computational framework, changing the constituent layers or their stacking can alter the relevant electronic degrees of freedom and symmetries~\cite{bistritzer2011moire,wu2019tmd_topological,angeli2021gamma_valley,calugaru2025mpoint}.
The implementation must account for the resulting interactions and respect the symmetries of the Hamiltonian, even when the electronic state breaks them spontaneously~\cite{lu2025numerical_moire}.

In many high-throughput electronic-structure studies~\cite{marzari2021materials_design}, standardized descriptions of atomic composition and structure allow researchers to reuse an entire computational workflow across materials~\cite{huber2021common_workflows}.
Automating these workflows~\cite{curtarolo2013high_throughput,jain2015fireworks} has greatly expanded the scope of computational materials discovery~\cite{ceder1998cathode,zunger2018inverse},
enabling large-scale initiatives such as the Materials Project~\cite{jain2013materials_project} and systematic catalogues of topological materials~\cite{zhang2019topological_catalogue,vergniory2019topological_catalogue,tang2019topological_search}.
Extending such surveys to interaction-driven phases and excitations often requires methods beyond commonly used density-functional approximations~\cite{onida2002gw_bse,kotliar2006dmft,you2026moire_wigner_excitons}.
Many-body libraries provide reusable solvers~\cite{parcollet2015triqs,levy2026autohf}, but the effective Hamiltonian and its numerical representation can vary across different classes of materials.
For each model, researchers must choose an appropriate basis and interaction form, construct different initial guesses for competing states, and check physical consistency and convergence~\cite{kwan2025mean_field_guide}. 
Even with a common solver, adapting and validating numerical implementations across different Hamiltonians remains a major obstacle to automation.

AI agents that couple large language models (LLMs) to computational tools~\cite{yao2023react,feng2026agentic_ai,nagele2026agentic_exploration} can help  overcome this challenge. They can
adapt existing code to a model specification, run calculations, and revise the implementation in response to test results~\cite{yang2024sweagent}.
Scientific applications include prompt-guided Hartree--Fock derivations~\cite{pan2025quantum_many_body_llm},
human-supervised implementation and validation of many-body algorithms~\cite{zhou2026paper_to_program}, and many-body perturbation-theory workflows using domain knowledge and deterministic execution~\cite{zhang2026llm_mbpt}.
Recent studies have also explored automated verification of many-body calculations~\cite{deng2026physvec} and the determination of quantum phase diagrams~\cite{nys2026quantummatterexplorer}.
Even with a correct implementation, an automated search can miss the lowest-energy state.
In our twisted bilayer graphene benchmark, for example, the spin-polarized and valley-polarized states converged faster than the intervalley-coherent ground state (Sec.~\ref{sec:diagnosis}).

\begin{figure*}[t]
\centering
\includegraphics[width=\textwidth]{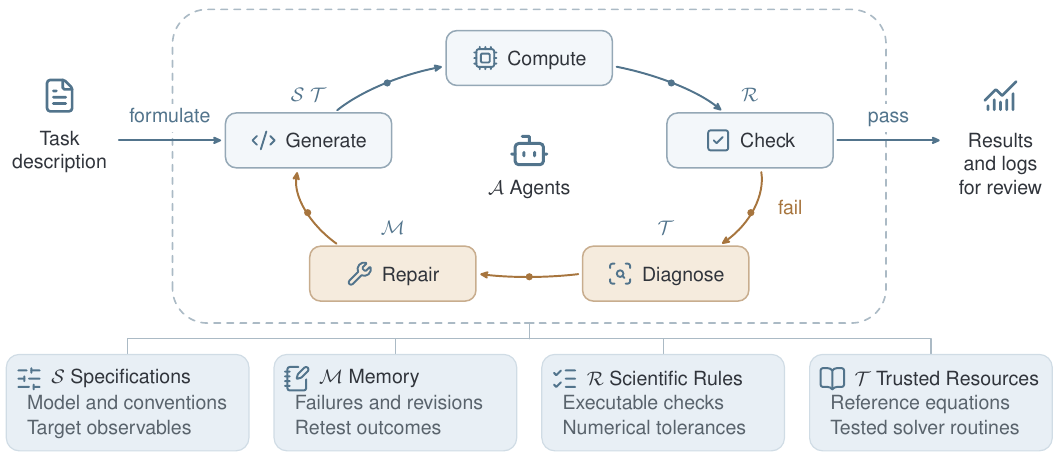}
\caption[SMART workflow for interacting-electron calculations]{
SMART workflow for interacting-electron calculations.
The task is described in natural language and supplemented by model specifications and input files.
Agents $\mathcal{A}$ generate and run code using specifications $\mathcal{S}$ and trusted resources $\mathcal{T}$.
At each checkpoint (filled circle), runtime hooks enforce the checks prescribed by scientific rules $\mathcal{R}$.
Failed checks or missing evidence trigger diagnosis and repair (orange arrows).
Agents log failures and corrections in memory $\mathcal{M}$ and repeat the affected checks.
Once all required checks pass, the agents submit the results and validation records for human review.
The four boxes below the loop give selected examples.
Icons adapted from Lucide~\cite{lucide2026icons}.
}
\label{fig:SMART}
\end{figure*}

Here we introduce SMART, a framework for automating and verifying many-body calculations. 
The framework takes its name from the five components shown in Fig.~\ref{fig:SMART}, namely specifications ($\mathcal{S}$), memory ($\mathcal{M}$), agents ($\mathcal{A}$), scientific rules ($\mathcal{R}$), and trusted resources ($\mathcal{T}$). 
LLM agents translate model specifications into Hamiltonian and interaction routines that can be integrated with reusable numerical solvers. 
Runtime hooks enforce physical and numerical checks and record the results for independent verification.

We benchmark SMART using self-consistent Hartree--Fock (HF)
theory, which provides a common variational framework for studying competing phases across different models and numerical representations (Table~\ref{tab:hf_representations}).
The benchmark comprises six problems at fixed parameters and one scan of an exciton-condensate phase diagram. 
SMART is compared with two ablations, which are reduced versions of the framework. BARE supplies only the problem package. SKILL adds reusable HF routines and optional checks but no runtime hooks. Across seven LLMs and the six fixed-parameter problems, the  averaged success rate of tasks increases from 76\% under BARE to 89\% under SKILL and 94\% under SMART. The fraction of machine-verifiable records retained increases from 28\% to 56\% and 93\% [Fig.~\ref{fig:benchmark_success}(a)]. The gain in task success over SKILL is offset by fewer successes on the phase-diagram scan.

We then apply SMART to 50 moiré materials across 5,884 parameter points to identify conditions under which interactions isolate a nearly flat Chern band with near-ideal quantum geometry, a combination of properties favorable for realizing fractional Chern insulators (FCIs).
The survey in Fig.~\ref{fig:ideal_bands} singles out AB-stacked twisted SnSe$_2$. At $\nu=-1$, HF predicts quantum anomalous Hall (QAH) order at both $3.5^\circ$ and $3.75^\circ$, but only at $3.5^\circ$ does the isolated Chern band remain flat with near-ideal quantum geometry.

\section{SMART Framework and Hartree--Fock Implementation}
\label{sec:middleware}

\subsection{Components and Computational Workflow}
Unlike conventional electronic structure workflows, where fixed code and inputs yield deterministic outputs, LLM agents are inherently stochastic. Given the same task description and solver, repeated runs can produce different codes, intermediate errors, and reports. Reproducibility in this setting requires that independent runs reach the same physical results within the stated tolerances. Verifiability further requires retaining the generated artifacts needed to audit and replay a run, including the input prompts, generated code, solver routines, numerical outputs, convergence logs, and error messages.

Based on this spirit, we introduce SMART and the workflow in Fig.~\ref{fig:SMART} organizes each calculation into a life cycle of
implementation, execution, validation, and revision. 
SMART formalizes familiar practices in electronic-structure calculations: it explicitly specifies the physical assumptions underlying each model and implements the corresponding physical and numerical validation criteria as automated checks.
The framework builds on workflow automation~\cite{huber2020aiida},
code reuse and testing~\cite{wilson2014best_practices},
specification-guided implementation~\cite{zhou2026paper_to_program},
and interaction between LLMs and external
verifiers~\cite{kambhampati2024llm_modulo}.

For each task, specifications $\mathcal{S}$ define the physical model (Hamiltonian),
numerical conventions, and target observables, following established
principles for reproducible simulation
descriptions~\cite{waltemath2011miase}.
They also define the acceptance criteria.
Trusted resources $\mathcal{T}$ supply reference equations, reusable
numerical routines, and documentation.
Guided by these inputs, coding agents $\mathcal{A}$ assemble and
execute an implementation of the specified problem.
The generated code and supplied routines must use consistent
conventions.

Scientific rules $\mathcal{R}$ express the requirements as numerical
tests with specified tolerances and execution
stages~\cite{roy2005verification,kanewala2014testing_scientific_software}.
Using numerical feedback to guide revision is motivated by
tool-assisted correction~\cite{gou2024critic} and by observed
limitations of self-correction without external feedback in reasoning
tasks~\cite{huang2024self_correction}.
Long-context evaluations also show sensitivity to the position of
relevant information~\cite{liu2024lost_in_middle}.
To enforce these requirements as the agent's context is updated or
condensed during a long workflow, SMART uses \textit{runtime hooks}:
commands executed by the agent framework outside the language model
at prescribed checkpoints~\cite{anthropic2026hooks}.
Hooks trigger the required checks and return their numerical
diagnostics to the agent.
A calculation remains incomplete if a required check fails or its
numerical evidence is missing. 
Thus, completion requires explicit numerical evidence and does not
depend on the agent recalling every instruction from earlier context.

Memory $\mathcal{M}$ records failures, their numerical context,
attempted corrections, and the outcomes of subsequent
tests.
This use of retained feedback is related to verbal reinforcement
learning, in which textual reflections inform subsequent agent
decisions without updating the language-model
parameters~\cite{shinn2023reflexion}.
The agent consults relevant records and $\mathcal{T}$ when selecting
a correction, then reruns the affected checks.
Unresolved failures remain documented.
Results are reported with their physical assumptions, numerical
settings, and validation records; reproducibility also requires
preserving the generated code, numerical resources, and software
environment~\cite{sandve2013reproducible}.

SMART combines autonomous execution with human scientific supervision.
Researchers define or review the modeling assumptions and acceptance
criteria and examine the computed observables and numerical diagnostics.
Automated checks assess agreement with specified requirements;
researchers judge whether the assumptions and numerical evidence
support the physical interpretation.
Their assessment can motivate additional tests or revisions to the
calculation.

At the framework level, human review and accumulated calculation
records can guide revisions to specifications, trusted resources,
and scientific checks as further problems and failure modes are
encountered.
Additional checks extend the conditions being tested, whereas changes
to physical constraints alter the allowed states and require scientific
justification.
Revisions must be versioned, with affected results reassessed.
Reproducible comparisons require identifying these versions,
specifying whether memory is retained or reset between attempts,
and recording human interventions.

\subsection{Hartree--Fock Formulation and Implementation}
\label{sec:hf}

We use HF
theory~\cite{hartree1928,fock1930,roothaan1951}
to examine SMART for three reasons.
First, HF combines a common variational formulation with different
numerical representations, allowing a shared protocol to be examined
across distinct physical problems.
Second, constructing interaction kernels, exploring competing ordered
states, and controlling self-consistent-field (SCF) convergence are
recurring tasks in quantum many-body calculations.
Third, HF connects to subsequent response and correlation calculations,
including time-dependent HF (or generalized random phase approximation)~\cite{mclachlan1964tdhf},
$GW$~\cite{hedin1965gw} and the Bethe--Salpeter
equation~\cite{rohlfing2000bse},
and coupled cluster~\cite{bartlett2007cc}.

To connect model-specific routines with reusable solvers, we first
establish the Hamiltonian and density-matrix conventions.
We write $H=H_0+H_{\mathrm{int}}$, with
\begin{equation}
    H_0=\sum_{ab}h_{ab}c_a^\dagger c_b,
    \qquad
    H_{\mathrm{int}}
    =\frac{1}{2}\sum_{abcd}
    V_{ab;cd}c_a^\dagger c_b^\dagger c_d c_c,
    \label{eq:hamiltonian}
\end{equation}
where $H_0$ and $H_{\mathrm{int}}$ are the one-body and interaction
contributions.
The composite indices $a,b,c,d$ label single-particle basis states,
including momentum, orbital, layer, spin, and valley.
The operators $c_a^\dagger$ and $c_a$ create and annihilate an electron
in state $a$.
The coefficients $h_{ab}$ and $V_{ab;cd}$ are the one-body matrix element and the corresponding interaction kernel.

Following the density-matrix formulation of
HF~\cite{lowdin1955hf_density_matrix}, we use the single-particle density
matrix, defined here by $\rho_{ab}=\langle c_b^\dagger c_a\rangle$,
to connect the SCF solver, trial states (order parameter), and
validation procedures.
Here $\langle O\rangle$ denotes the expectation value of an operator
$O$ in the specified HF state or finite-temperature mean-field ensemble.
For fixed model conventions, $\rho$ determines the Hartree and Fock
contributions and the HF energy.
Its diagonal entries describe occupations, while its off-diagonal
entries describe coherences in the chosen basis.
It therefore provides a common representation for constructing
competing initial states and saving solutions whose observables can
be independently recomputed. We describe below how the five components of SMART enter an HF calculation.

\medskip
\noindent
\textit{Specification ($\mathcal{S}$).}
For each HF problem, the specifications fix the basis ordering, momentum mesh, interaction normalization, and treatment of background terms. If reference subtraction is required, $\rho_{\mathrm{ref}}$ denotes the declared reference density matrix, and the protocol states which terms use $\delta\rho=\rho-\rho_{\mathrm{ref}}$. It also specifies where momentum-summation weights enter, so that normalization factors included in an interaction kernel are not applied again when it is contracted with $\rho$. These definitions establish the conventions that the Hamiltonian and energy routines must share.

The specifications prescribe the initial states (order parameter), occupation scheme, numerical settings, convergence tolerances, and saved outputs. They distinguish the symmetries of an initial density matrix from constraints enforced throughout SCF iteration. Additional trial states or physical constraints can be introduced as the scientific question develops, but their effect on the explored variational space must be stated. Table~\ref{tab:hf_representations} summarizes the four numerical representations and their characteristic implementation issues. They share the density-matrix formulation and organization of the workflow, while their basis structures and interaction routines differ. Their equations and conventions are detailed in Appendix~\ref{app:conventions}.

\medskip
\noindent
\textit{Trusted Resources and Agents ($\mathcal{T}$ and $\mathcal{A}$)}.
The trusted resources $\mathcal{T}$ supply reusable solver routines, reference equations, and documentation for the supported formulations.
We organize these resources as modular agent skills~\cite{anthropic2025agent_skills}. Guided by $\mathcal{S}$, the coding agents $\mathcal{A}$ construct the model-specific Hamiltonian and interaction routines and connect them to the supplied solver. This division concentrates code generation on the parts that change between problems.
Corrections to supplied routines require their own validation before those routines are reused.

For each prescribed initial density matrix, the assembled solver constructs the mean-field Hamiltonian, determines its eigenstates and occupations, and updates the density matrix according to the specified iteration scheme. The resulting solutions are checked for convergence and compared using energies or, at finite temperature, free energies under common conditions. This connects the search over competing initial states to the physical comparison of the resulting HF solutions.

\medskip
\noindent
\textit{Scientific rules ($\mathcal{R}$).}
For HF, validation follows the calculation from implementation through
self-consistency to assessment of the converged solutions.
Before SCF iteration, checks examine consistency among the Hamiltonian,
interaction terms, and total-energy functional.
During iteration, the solver monitors particle number and convergence
of the density matrix and energy.
After convergence, problem-dependent tests assess imposed symmetries,
numerical resolution, and the observables used to identify the proposed
phase.
Consistency between the Hamiltonian and energy functional cannot
exclude an error shared by both implementations; validation therefore
also requires independently established equations or reference
calculations.
The protocol specifies the applicable tests, their tolerances, and
execution stages.
Runtime hooks enforce these checks during code development and execution.
The agent can mark the task complete only after the checks pass and the numerical results are recorded.

\medskip
\noindent
\textit{Memory and revision ($\mathcal{M}$).}
For each failed HF check, the agent records in $\mathcal{M}$ (stored as Markdown files) the numerical
diagnostics, the suspected cause, the attempted correction, and the outcome
of the retest.
The agent uses this history to guide further revisions
and repeats the affected checks at the original convergence tolerances.
If an unconverged state could lie below the lowest converged solution,
the ground state will be labeled as unresolved. These records are transferable across different projects and platforms. The benchmarks below assess this HF realization of SMART.

\section{Benchmarking SMART}

\subsection{Benchmark Problems and Evaluation Protocol}
\label{sec:hf_hierarchy}

We test SMART on the seven representative HF problems listed in Table~\ref{tab:hf-complexity}, covering exciton condensation~\cite{jerome1967excitonic,shao2024exciton_bilayer}, altermagnetism~\cite{kaushal2024lieb_altermagnetism}, Wigner crystals~\cite{wigner1934,trail2003uhf_wigner}, anomalous Hall crystals~\cite{soejima2025lambda_jellium,tan2024parent_berry,dong2024ahc_stability}, and competing orders in multilayer graphene~\cite{chatterjee2022rtg_ivc,bultinck2020tbg_ground_state}.
The benchmarks probe spontaneous symmetry breaking, including interflavor coherence and charge and spin order, as well as band topology, adapting capability-based testing~\cite{ribeiro2020checklist} to many-body calculations in low-dimensional materials. Full problem definitions and required outputs are given in Appendix~\ref{app:problems}.
Figures~\ref{fig:app_cases} and~\ref{fig:app_graphene} show representative solutions on the reference grids.

To separate the reproducibility of the computational process from the verifiability of the saved records, we benchmark SMART against two ablations that omit parts of the framework. All three test conditions start from the same package containing the specification $\mathcal{S}$, single-particle inputs, and post-processing scripts, with no HF solvers, reference solutions, or grading tests. Under BARE, the agent receives only this package ($\mathcal{S}$), testing whether a language model can produce consistent physical results and usable records from the model specification alone. SKILL adds the trusted solver routines ($\mathcal{T}$) and optional check scripts ($\mathcal{R}$), without runtime hooks or required failure records ($\mathcal{M}$). Comparing SKILL with BARE isolates how far standardizing the numerical solvers and supplying optional checks goes toward reproducible outcomes across runs and models. SMART uses runtime hooks to enforce those checks and automatically records convergence histories, input hashes, and code-check results. When a check fails, the agent is prompted to document the suspected cause, attempted correction, and retest outcome in memory ($\mathcal{M}$). Comparing SMART with SKILL manifests
the effect of enforced verification and mandatory record keeping on both calculation reliability and independent auditability.

We define an attempt as a single agent run on one benchmark problem under one of the three conditions, including any revisions and retries. One repetition comprises all 21 attempts for a given LLM.
For each LLM and agent platform, we keep the model settings, initial memory, tool access, human assistance, and external grading fixed. SMART is allocated more time per attempt to accommodate the additional checks and subsequent revisions as detailed in Appendix~\ref{app:runs}.
\begin{figure*}[t]
\centering
\includegraphics[width=\linewidth]{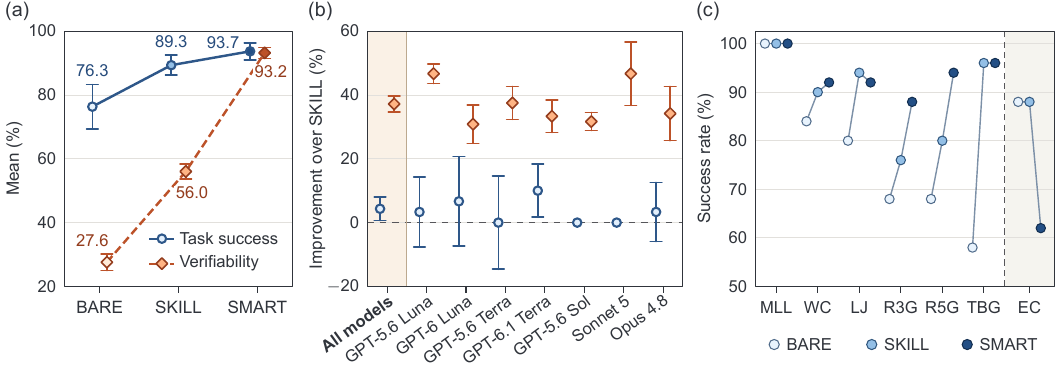}
\caption[Task success and verifiability under BARE, SKILL, and SMART]{
Task success and verifiability across seven Hartree--Fock benchmarks for SMART and two ablations.
BARE supplies the problem package ($\mathcal{S}$), SKILL adds solver routines ($\mathcal{T}$) and optional checks ($\mathcal{R}$),
and SMART uses runtime hooks to enforce the checks and record their results, with failure diagnoses kept in $\mathcal{M}$.
(a) Success rate (blue circles) and fraction of machine-verifiable records retained (diamonds) on six
fixed-parameter problems (300 attempts per condition). The four records are convergence logs,
input hashes, results of code checks, and failure diagnoses.
(b) Differences in success rate and the fraction of records retained (SMART minus SKILL, \%) for each model and for all models combined (shaded).
Error bars show 95\% confidence intervals based on Student's $t$ distribution across repetitions
(5 or 10 per model, 50 total) [Appendix~\ref{app:intervals}].
(c) Success rates over 50 attempts per condition on the modified Lieb lattice (MLL),
Wigner crystal (WC), $\lambda$-jellium (LJ), rhombohedral trilayer and pentalayer graphene
(R3G and R5G), twisted bilayer graphene (TBG), and exciton-condensate phase diagram (EC, shaded).
The EC scan is excluded from (a,b), see detailed discussion in Sec.~\ref{sec:diagnosis}.
}
\label{fig:benchmark_success}
\end{figure*}

A SMART run proceeds in four steps. First, the agent writes a machine-readable declaration fixing the inputs, initial states, convergence tolerances, iteration caps, mesh or cutoff refinements, and required checks. Convergence tolerances cannot be relaxed once results are seen. Second, the agent writes the model-specific routines and runs the code checks on a short test pass. A pre-run hook blocks production until every check passes on the current code and inputs. Third, after the production run, a second hook inspects the saved logs for convergence residuals, iteration counts, physical checks, and file hashes. Unconverged starts are kept and labeled without being ranked, and the ground state is marked unresolved if an unconverged start could lie lower in energy. Fourth, any blocked run enters a revision loop of up to eight cycles, logging each hypothesis, edit, and retest in $\mathcal{M}$ while keeping failed attempts.

\subsection{Reliability across Benchmark Problems}
\label{sec:results}

We evaluate each attempt of agent run on two measures. An attempt succeeds when its final report states the requested conclusion and its results agree with the reference values. The detailed scoring criteria are given in Appendix~\ref{app:grading}.
We verified the reference results with independent HF codes written by the authors and reviewed with Claude Opus 5.5 from the problem statements. To check grading consistency, we used a second language-model grader, blind to the model, condition, and original decision. It agreed on 37 of 42 randomly selected attempts and judged the other five more strictly.

We use eight indicators of verifiability as listed in Table~\ref{tab:verifiability_indicators} of Appendix~\ref{app:protocol} to score the generated results: four concern machine-verifiable records and four assess the final report. For each record, a script checks whether the saved files contain the required information. We report the fraction of records retained and a broader verifiability score based on all eight indicators. We evaluate task success, verifiability, and resource use (wall time and tokens, Appendix~\ref{app:cost}) separately~\cite{kapoor2025agentsmatter}, and repeat every benchmark to check run-to-run consistency~\cite{yao2025taubench}.

Figure~\ref{fig:benchmark_success} summarizes
50 repetitions of the benchmark across seven LLMs (five via the Codex CLI and two
via Claude Code, details are given in Appendix~\ref{app:protocol}). We analyze the drop in success on the exciton-condensate scan separately in Sec.~\ref{sec:diagnosis}. 
Across the six fixed-parameter problems (900 attempts), the task success rate rises from $76\%$ under BARE to $89\%$ under SKILL and $94\%$ under SMART. At the same time, the 95\% confidence intervals across repetitions narrow from BARE to SKILL and SMART [Fig.~\ref{fig:benchmark_success}(a)], reflecting substantially improved run-to-run reproducibility.

Table~\ref{tab:success_by_problem} gives the counts behind the success rates in Fig.~\ref{fig:benchmark_success}(c).
Relative to SKILL, SMART gains 13 successes on these six problems (281 vs.\ 268) and loses 13 on the exciton-condensate phase diagram (31 vs.\ 44). Across all seven problems, SKILL and
SMART each yield 312 successes in 350 attempts ($89\%$), compared with
$78\%$ under BARE. Notably, the entire net gain of 13 successful attempts over SKILL across the six benchmarks comes from the three most challenging graphene problems, rated as high complexity as in Table~\ref{tab:hf-complexity}. Their success rate rises from $65\%$ to $84\%$ and then to $93\%$.
Under BARE, the success rate is $100\%$ on the real-space Lieb lattice,
$84\%$ on the Wigner crystal, $80\%$ on $\lambda$-jellium, $68\%$ on rhombohedral trilayer and pentalayer graphene, and $58\%$ on twisted bilayer graphene.
On the three graphene benchmarks, failed runs usually miss the reference ground state. In twisted bilayer graphene, most failed runs give no answer, mostly because the intervalley-coherent starts do not converge. In pentalayer graphene, runs return a metallic or weakly modulated state instead of the Wigner crystal. In trilayer graphene, the most common error keeps the $\bq=0$ exchange term that the problem sets to zero. This term lowers the energy by $1.07$~meV per electron and changes the $\sim 1~\mu$eV-per-electron splittings among competing states. On twisted bilayer graphene, SKILL and SMART both reach $96\%$. On pentalayer graphene, the success rate rises to $80\%$ under SKILL and $94\%$ under SMART.

Figure~\ref{fig:by_model} shows that success rates vary most across models under BARE, ranging from $43\%$ to $100\%$. Opus~4.8, GPT-6.1 Terra, and GPT-5.6 Sol succeed in $97\%$--$100\%$ of attempts, whereas GPT-5.6 Luna ($57\%$) and Sonnet~5 ($43\%$) lag behind. Under SKILL and SMART, GPT-5.6 Luna rises to $88\%$ and $92\%$ and Sonnet~5 reaches $93\%$ in both conditions, tightening the overall range to $83\%$--$97\%$ (SKILL) and $90\%$--$100\%$ (SMART). GPT-6.1 Terra shows the largest decline in success rate, from $98\%$ under BARE to $85\%$ under SKILL. The decline is confined to pentalayer graphene. In 9 of 10 SKILL repetitions, no initial state converged within 50 iterations and the agent declined to rank the unconverged states. SMART resolved the convergence problem in every run. Across conditions, the failure modes also shift: under BARE, 43 of 71 failed runs report a wrong answer, compared with 8 of 32 under SKILL (where most stop short of a conclusion) and 10 of 19 under SMART.

The diamonds in Fig.~\ref{fig:benchmark_success}(a) give the fraction of machine-verifiable records retained.
Across all problems except exciton condensate, this fraction rises from $28\%$ under BARE to $56\%$ under SKILL and
$93\%$ under SMART.
The four records are convergence logs, input hashes, results of code checks, and failure diagnoses. The difference in retention rates (SMART minus SKILL) is $37.2\%$ overall and at least $30\%$ for every model [Fig.~\ref{fig:benchmark_success}(b)].
The leftmost blue circle in Fig.~\ref{fig:benchmark_success}(b) gives the pooled difference in success rates ($4.3\%$), including reruns of 28 attempts for the fixed-parameter problem interrupted by a scheduling defect (Appendix~\ref{app:scheduling}). Under BARE, GPT-6.1 Terra and GPT-5.6 Sol achieve success rates of $98\%$ and $100\%$ but retain only $40\%$ and $27\%$ of the records, respectively. Under SMART, they retain $90\%$ and $97\%$, with success rates of $95\%$ and $97\%$. SMART automatically records convergence histories, input hashes, and results of code checks. All three appear in $99\%$ of SMART reports versus $9\%$ under SKILL.

The broader verifiability score also includes four checks on the
final report. Across all eight indicators, the mean score rises from
$44\%$ under BARE to $61\%$ under SKILL and $92\%$ under SMART.
The difference between SMART and SKILL in this score is $30.8\%$ overall and at least $22\%$ for each model (Fig.~\ref{fig:by_model}). A blind review of 36 reports by two LLM graders finds that SKILL and SMART already score similarly on the four report-level indicators ($91\%$ vs.\ $92\%$, Appendix~\ref{app:protocol}). 

\subsection{Failure Diagnosis and Workflow Refinement}
\label{sec:diagnosis}

In one SMART run on twisted bilayer graphene, the spin- and
valley-polarized states converged, but both intervalley-coherent starts
stalled. The hook flagged the ground state as unresolved. Following the
revision loop in Fig.~\ref{fig:SMART}, the agent logged the failure in
$\mathcal{M}$ and switched from linear to Anderson mixing~\cite{anderson1965mixing}. Both starts
then converged at the original tolerance (Appendix~\ref{app:case_tbg}).

The exciton-condensate scan exposed a limitation of the original SMART rules, which assessed convergence at each parameter point independently. Each scan compares two initial states at 1,600 points. Codex models succeeded in 21 of 40 attempts under SMART and 34 of 40 under SKILL. Claude models succeeded in all 10 under each condition.

The difficulty originates at the phase boundary, where the free energy flattens with respect to the order parameter and linear mixing converges slowly. The agents used accelerated mixing to speed up convergence, in several runs only after a hook flagged too many unconverged points. Where the free-energy gain of the condensate is small, an accelerated step can drive the ordered seed into the symmetric solution, which is also a stationary point. Both initial states then yielded the same free energy. SMART accepted the symmetric state without checking whether the condensate found at neighboring points persisted there. This collapse accounts for 10 of the 19 Codex failures. Of the remaining runs, three were left unresolved by slowly relaxing states, four failed to finish, and two mislabeled the normal insulator and the semimetal.

We revised the scan rules to use continuity across the phase diagram. The updated rules count states that settle at the lowest converged energy as resolved, compare energies across passes, and reinitialize isolated points with anomalous phase labels from converged neighbors. In a separate test on GPT-5.6 Luna, GPT-6 Luna, and GPT-6.1 Terra, success rose from 18 of 30 attempts (60\%) under the original rules to 11 of 15 (73\%, five per model) under the revised rules. Claude again succeeded in all 10 attempts. The four remaining Codex failures involved one order collapse, one state lost during a rerun, and two timeouts. A spot check on the other six problems yielded 10 correct answers in 12 attempts across GPT-5.6 Luna and Sonnet 5. All benchmark figures and tables use the original rules.

Across the three band-projected problems in Table~\ref{tab:success_by_problem} (LJ, R5G, and TBG), the success rate was $94\%$ for SMART (141 of 150 attempts) and $90\%$ for SKILL.
For surveys without reference solutions, SMART's main advantage is verifiability.
The saved records let us check which competing states converged and compare their energies. In the six fixed-parameter benchmarks, however, 10 of 300 SMART attempts passed the required checks but yielded incorrect results. In Sec.~\ref{sec:scan}, we therefore test the phase assignments by refining the momentum mesh, widening the band window, and comparing with an independent HF survey run separately by an advanced model (Claude Opus~5.5).

\begin{figure*}[t]
\centering
\includegraphics[width=\linewidth]{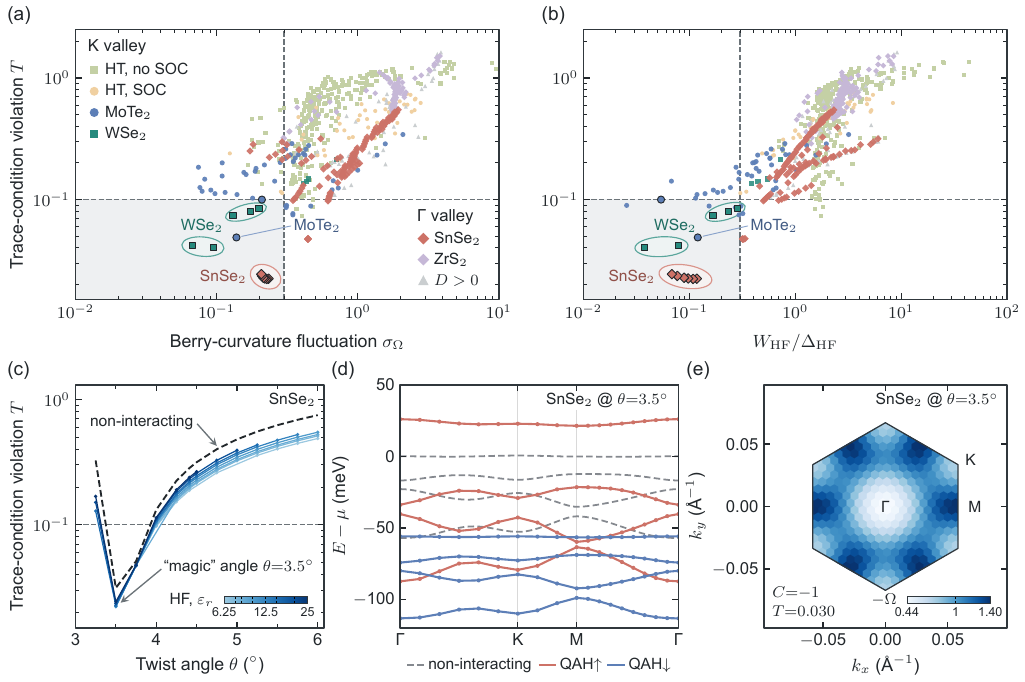}
\caption[Hartree--Fock search for near-ideal flat Chern bands]{
Hartree--Fock (HF) search for near-ideal flat Chern bands.
Trace-condition violation $T$ versus Berry-curvature fluctuation $\sigma_\Omega$ (a)
and bandwidth-to-gap ratio $W_{\mathrm{HF}}/\Delta_{\mathrm{HF}}$ (b) for 660 resolved quantum anomalous Hall states.
Panels (a,b) share a legend. The $K$-valley models include high-throughput (HT) sets
with and without spin--orbit coupling (SOC) and literature models for MoTe$_2$ and WSe$_2$.
The $\Gamma$-valley models include Ising SOC. Triangles mark positive displacement field ($D>0$).
Shading marks the region below both thresholds in each panel.
Black outlines identify the 13 states satisfying $T\le0.1$, $\sigma_\Omega\le0.3$, and
$W_{\mathrm{HF}}/\Delta_{\mathrm{HF}}\le0.3$ (Tab.~\ref{tab:near_ideal}).
Ellipses group nearby WSe$_2$ and SnSe$_2$ points.
(c) $T$ versus twist angle for AB-stacked twisted SnSe$_2$ at $\nu=-1$.
The arrow marks the ``magic'' angle $\theta=3.5^\circ$, where $T$ reaches its lowest sampled value.
HF deepens the non-interacting minimum (black dashed curve) for all six resolved
relative permittivities sampled there ($\varepsilon_r=$\,$8.33$--$25$, logarithmic color scale). Unresolved states are omitted.
At $\varepsilon_r=6.25$ the lowest state between $3.25^\circ$ and $3.75^\circ$ is not QAH, so this curve starts at $4^\circ$.
(d) Four spin-degenerate non-interacting bands (gray dashed) and spin-resolved HF bands at $\theta=3.5^\circ$ and $\varepsilon_r=10$,
each relative to its chemical potential.
(e) Berry curvature of the corresponding empty spin-up HF band ($C=-1$) in units of $2\pi/A_{\mathrm{BZ}}$, plotted as $-\Omega$. The state with opposite spin polarization is degenerate.
The $k$-meshes are $12\times12$ in (a)--(c) and $18\times18$ in (d,e).
}
\label{fig:ideal_bands}
\end{figure*}

\section{High-throughput calculations for ideal flat-band materials}
\label{sec:scan}

We use SMART to search for moir\'e materials in which interactions isolate a flat Chern band with near-ideal quantum geometry. Such bands are promising candidates for zero-field FCIs~\cite{dong2023ahc_pentalayer,dong2024ahc_part1}.
From a catalog of twistable materials~\cite{jiang2026twistable_db}, we select hexagonal $K$-, $M$-, and $\Gamma$-valley entries covered by validated continuum models and compile 192 literature parameter sets spanning 117 materials. They include MoTe$_2$ and WSe$_2$ parameterizations~\cite{wang2024mote2_fci,reddy2023fqah_tmd,wu2019tmd_topological,jia2024mfci1,devakul2021magic_tmd}, high-throughput $K$-valley homobilayer models~\cite{nakatsuji2025highthroughput}, representative $M$-valley models~\cite{calugaru2025mpoint}, and $\Gamma$-valley models with and without Ising spin-orbit coupling~\cite{pi2026gamma_ising,angeli2021gamma_valley}.
From the 176 high-throughput parameter sets, we select 57 that host an isolated flat band at the band edge for twist angles between $1.5^\circ$ and $4^\circ$. Together with the literature models and the $\Gamma$-valley models with Ising spin-orbit coupling, the HF survey encompasses 66 parameter sets across 50 distinct materials. Sweeping each set across twist angle, permittivity, filling, and displacement field results in a total of 5,884 parameter points.

We first checked the non-interacting models against published band structures and Chern numbers. We then apply SMART with Claude Opus~4.8, which writes a band-projected HF program for each class of models. Each program must pass the workflow's acceptance tests at representative points before the full scan. The programs project the dual-gate screened Coulomb interaction $V(q)=e^2\tanh(qd)/(2\epsilon_0\varepsilon_r q)$ onto the active bands [Eq.~(\ref{eq:app_proj_hint})]. They supply these model-specific matrix elements to a common HF solver.
We vary twist angle, dielectric permittivity $\varepsilon_r$, and displacement field at integer fillings $\nu=\pm 1, \pm2$. At each point, SMART selects the lowest-energy solution among competing orders. The survey yields 3,817 resolved HF ground states, including 660 quantum anomalous Hall (QAH) states across 24 materials (Appendix~\ref{app:survey}). At these points, the lowest-energy state has converged, and all unconverged initializations have higher energy (Appendix~\ref{app:survey_checks}).

To identify FCI candidates, we evaluate the Berry curvature $\Omega(\bk)$ and Fubini--Study quantum metric $g(\bk)$ of the self-consistent HF wavefunction and compute the trace-condition violation
\begin{equation}
T = \frac{1}{2\pi}\int_{\mathrm{BZ}} \left(\operatorname{tr}g(\bk) - |\Omega(\bk)|\right) d^2k \ge 0
\end{equation}
and the relative Berry-curvature fluctuation $\sigma_\Omega = \mathrm{std}(\Omega)/|\langle\Omega\rangle|$~\cite{jackson2015geometric_stability,parker2026fci_indicators}. A band with $T = \sigma_\Omega = 0$ reproduces lowest-Landau-level geometry~\cite{roy2014band_geometry,wang2021exact_ll}. For this survey, we classify a mean-field Chern band as near-ideal when $T \le 0.1$, $\sigma_\Omega \le 0.3$, and $W/\Delta \le 0.3$, where $W$ is the active carrier bandwidth and $\Delta$ is the HF charge gap.

Figure~\ref{fig:ideal_bands}(a,b) maps the quantum geometry and flatness of the 660 resolved QAH
states. Only 13 meet all three criteria.
The search recovers twisted MoTe$_2$, where fractional quantum anomalous Hall states have been observed~\cite{cai2023fqah_mote2,zeng2023fci_mote2,park2023fqah_mote2,xu2023fqah_mote2}, and twisted WSe$_2$, where they have been predicted~\cite{reddy2023fqah_tmd}.
In AB-stacked twisted SnSe$_2$, Pi \textit{et al.} predicted a $C=1$ QAH phase at $\nu=-1$~\cite{pi2026gamma_ising}.
Their single-band exact diagonalization calculations at fractional fillings did not establish an FCI for the physical band dispersion.

At $\nu=-1$, we find that the six lowest values of $T$ across our HF survey all occur in SnSe$_2$ at $\theta=3.5^\circ$.
The twist-angle scan in Fig.~\ref{fig:ideal_bands}(c) shows that HF deepens the minimum in $T$ already present in the non-interacting band for all six resolved permittivities at this angle. At $\varepsilon_r=7.5$, the QAH state and a $C=0$ state lie within 0.013~meV per moir\'e cell of each other, and the calculation does not resolve which is lower.
At $3.75^\circ$, QAH order persists over the same range of screening strengths, but both $\sigma_\Omega$ and $W/\Delta$ exceed our cutoffs (Appendix~\ref{app:near_ideal}).

At $3.5^\circ$ and $\varepsilon_r=10$, all three criteria remain satisfied on the finer $18\times18$ mesh (Appendix~\ref{app:survey_checks}).
The empty spin-up HF band in Fig.~\ref{fig:ideal_bands}(d) is narrow compared with the charge gap and has $C=-1$. Its Berry curvature has a single sign and is nearly uniform across the Brillouin zone, as shown in Fig.~\ref{fig:ideal_bands}(e).

For MoTe$_2$ and WSe$_2$, some QAH ground states found in single-band calculations are no longer the ground state in the multiband projections required by $\mathcal{R}$.
In five spin-degenerate $K$-valley examples, both projections considered in Appendix~\ref{app:c2} yield $|C|=2$.
As an independent check, we compare with a survey of the same points that Claude Opus~5.5 carried out with its own HF code and without runtime hooks (Appendix~\ref{app:survey_checks}). Where both calculations reach the same state, as for 728 of the 755 shared QAH states, $T$ and $\sigma_\Omega$ agree within $3\times 10^{-4}$ and $W$ within $0.006$~meV. All 13 near-ideal states are reproduced.
SMART's convergence checks help identify cases where the ground-state search may have missed a lower-energy solution. Among the 5,847 parameter points common to both surveys, the independent calculation found a lower-energy solution than SMART at 21.3\% of the 2,030 points classified as unresolved by SMART, compared with 8.6\% of the 3,817 points classified as resolved.

\section{Discussion}
\label{sec:discussion}

In SMART, LLM agents implement model Hamiltonians and interaction kernels for reusable HF solvers.
Runtime hooks enforce physical and numerical checks and record their results.
SMART documents conventions such as reference-density subtraction and the choice of initial states in versioned specifications and validation scripts that researchers can review alongside the solver code, as in cross-code verification studies in density-functional theory~\cite{lejaeghere2016dft_reproducibility,bosoni2024dft_verification}.
The ablation experiments in Sec.~\ref{sec:results} illustrate why we assess task success and verifiability separately.
On the six fixed-parameter problems, adding solver routines and optional checks raised the success rate from $76\%$ to $89\%$, and enforcing the checks raised it to $94\%$.
The latter gain was offset by fewer successes on the exciton-condensate scan.
SMART's most consistent improvement over SKILL was in verifiability, with the fraction of records retained rising from $56\%$ to $93\%$.
Even the two models that achieved success rates of $98\%$ and $100\%$ under BARE retained fewer than half of these records, which allow independent review even when no reference solution is available.

Of the 660 resolved QAH states in our survey of 50 moir\'e materials, only 13 met all three criteria for band flatness and quantum geometry.
In AB-stacked twisted SnSe$_2$, six of the 13 occurred at $\theta=3.5^\circ$ and $\nu=-1$, each at a different relative permittivity $\varepsilon_r$.
Both $3.5^\circ$ and $3.75^\circ$ support QAH order, but only at $3.5^\circ$ does the Chern band meet all three screening criteria. Whether the near-ideal band at $3.5^\circ$ supports an FCI remains an open and separate question, as interactions may broaden the band at fractional filling~\cite{pi2026gamma_ising}.

A second survey using a separate HF code reproduced all 13 near-ideal states.
As reported in Sec.~\ref{sec:scan}, it nevertheless found lower-energy solutions at $8.6\%$ of the 3,817 points SMART classified as resolved.
Even when all runs converge, the search can miss a competing state.
In the exciton-condensate benchmark of Sec.~\ref{sec:diagnosis}, for example, iterations from symmetric and exciton-coherent initial states sometimes converged to the same symmetric solution inside the condensed phase.
Assessing whether the search has adequately explored competing phases therefore still requires expert judgment, and SMART's records help researchers to decide whether to broaden the search.

Extending SMART beyond HF would allow us to test whether electronic correlations change the energy ordering of competing phases at integer fillings.
In moir\'e systems, HF Slater determinants have served as reference states in coupled-cluster calculations~\cite{ung2023wigner_moire,faulstich2023tbg_cc} and as trial wave functions in phaseless auxiliary-field quantum Monte Carlo~\cite{yang2024heterobilayer_afqmc,xiao2025tbg_afqmc}.
SMART could also support calculations within the (generalized) random-phase approximation~\cite{bohm1953rpa,thouless1960stability,thouless1961vibrational}, many-body perturbation theory~\cite{onida2002gw_bse,you2026moire_wigner_excitons} and exact diagonalization.
Each method requires its own numerical checks and reference benchmarks.
In the longer term, these extensions could enable the inverse design of moir\'e materials with a desired electronic phase~\cite{zunger2018inverse}.
For example, HF calculations could identify FCI candidates based on band flatness and quantum geometry.
Many-body calculations at fractional filling could then assess FCI stability and guide subsequent choices of material, twist angle, and dielectric environment.

\section*{Acknowledgment}
W.M. acknowledges the OpenAI Academic Researcher Program for providing access to OpenAI models and Codex. Computations were performed on the Roar Collab cluster (RRID:SCR\_026424) of Penn State's Institute for Computational and Data Sciences (RRID:SCR\_025154), with computing credits provided by the Center for Theory of Emergent Quantum Matter (C-TEQ) at Penn State.

\section*{Declaration of AI usage}
The authors conceived the ideas and designed the project. Beyond the AI agents and base models reported in the benchmark and in the large-scale mean-field screening, the authors used Gemini-Argon (Google), ChatGPT 6/6.3 Astra (OpenAI), and Claude Opus 5.5/5.6 (Anthropic) in preparing this manuscript, including figure preparation, data organization and language polishing. The authors take full responsibility for the content presented in this work.

\section*{Data Availability}
The SMART source code and test suite are openly available at \url{https://github.com/zybbigpy/SMART}~\cite{smartCode}. 
\wadd{The benchmark records will be made publicly available after publication.}

\hypersetup{linkcolor=navyblue, urlcolor=navyblue, citecolor=navyblue}
\appendix
\setcounter{dbltopnumber}{1}
\counterwithin*{figure}{section}
\counterwithin*{table}{section}
\renewcommand{\thefigure}{\Alph{section}\arabic{figure}}
\renewcommand{\thetable}{\Alph{section}\arabic{table}}
\renewcommand{\theHfigure}{appendix.\thefigure}
\renewcommand{\theHtable}{appendix.\thetable}

\section[Hartree--Fock formulation and implementation]{Hartree--Fock formulation and implementation}
\label{app:conventions}

All four representations in SMART use the same density matrix convention and energy functional.
The basis determines which interaction matrix elements the agent must construct and which checks are needed before comparing ordered states (Table~\ref{tab:hf_representations}).

\begin{table*}[t]
\caption[Hartree--Fock representations and checks]{
Four numerical representations used in the Hartree--Fock (HF) implementation of SMART.
Each row identifies the density matrix passed to the solver, the conventions fixed by the specification and a check sensitive to those conventions.
Here $\bk$ is a crystal momentum and $\bG,\bG'$ are reciprocal vectors.
The indices $\mu,\nu$ label internal degrees of freedom, $m,n$ active bands, $i,j$ lattice orbitals and $\sigma,\sigma'$ spin.}
\label{tab:hf_representations}
\begin{ruledtabular}
\begin{tabular}{p{.16\textwidth}p{.16\textwidth}p{.265\textwidth}p{.335\textwidth}}
\raggedright Representation & \raggedright Density matrix &
\raggedright Required conventions & \raggedright Implementation check\tabularnewline
\hline
\raggedright Direct $k\!\cdot\!p$ & \raggedright $\rho_{\mu\nu}(\bk)$ &
\raggedright Basis order, valley transfer, reference density &
\raggedright Check the flavor indices in exchange and the uniform Hartree term.\tabularnewline
\raggedright Folded plane wave & \raggedright $\rho_{\bG\mu,\bG'\nu}(\bk)$ &
\raggedright Reciprocal vectors, cutoff, translations &
\raggedright Check $n(0)=N_e$ and convergence of the density modulation with cutoff.\tabularnewline
\raggedright Band projected & \raggedright $\rho_{mn}(\bk)$ &
\raggedright Active bands, gauge, reference density, mesh weights &
\raggedright Check covariance of the self-energy and invariance of the energy under a change of basis.\tabularnewline
\raggedright Real space & \raggedright $\rho_{i\sigma,j\sigma'}$ &
\raggedright Cell map, Bloch phase, bond direction &
\raggedright Check bond counting and the energy of competing spin textures.
\end{tabular}
\end{ruledtabular}
\end{table*}

\subsection{Conventions shared by all representations}
\label{app:hf_common}

Throughout the appendices, we adopt the general Hamiltonian of
Eq.~(\ref{eq:hamiltonian}) with an unsymmetrized vertex $V_{ab;cd}$ and
the density-matrix convention
\begin{equation}
\rho_{ab}=\langle c_b^\dagger c_a\rangle.
\label{eq:density_convention}
\end{equation}
The Hartree--Fock energy functional reads
\begin{equation}
\begin{aligned}
E_{\mathrm{HF}}[\rho]
&=
\sum_{ab}h_{ab}\rho_{ba}
+\frac12\sum_{abcd}V_{ab;cd}\left(\rho_{ca}\rho_{db}-\rho_{da}\rho_{cb}\right),
\end{aligned}
\label{eq:hf_energy}
\end{equation}
with the Hartree and Fock self-energies
\begin{equation}
\Sigma^{\mathrm H}_{ac}=\sum_{bd}V_{ab;cd}\,\rho_{db},
\qquad
\Sigma^{\mathrm F}_{ac}=\sum_{bd}V_{ab;dc}\,\rho_{db},
\label{eq:hf_self_energy}
\end{equation}
yielding the mean-field Hamiltonian $h^{\mathrm{MF}}=h+\Sigma^{\mathrm H}-\Sigma^{\mathrm F}$ and total energy
\begin{equation}
\begin{aligned}
E_{\mathrm{HF}}[\rho]
=
\operatorname{Tr}[h\rho]
+\tfrac12\operatorname{Tr}\!\left[\left(\Sigma^{\mathrm H}[\rho]-\Sigma^{\mathrm F}[\rho]\right)\rho\right].
\end{aligned}
\label{eq:app_energy}
\end{equation}
With eigenvectors $W_{an}=\langle a|n\rangle$ of $h^{\mathrm{MF}}$ and occupations $f_n$, the solver constructs
\begin{equation}
\rho=WfW^\dagger,
\qquad
\rho_{ab}=\sum_n W_{an}\,f_n\,W_{bn}^*.
\label{eq:app_rho_from_W}
\end{equation}
Useful checks include $\operatorname{Tr}\rho=N_e$ for $N_e$ electrons and $\rho u=u$ for each fully occupied eigenvector $u$.
At zero temperature we fill the lowest levels, allowing fractional occupations in a degenerate Fermi shell.
At finite temperature ($k_{\mathrm B}=1$), we fix $\mu$ by particle number with $f_n=[1+e^{(\varepsilon_n-\mu)/T}]^{-1}$
and compare the free energies $F=E_{\mathrm{HF}}+T\sum_n[f_n\ln f_n+(1-f_n)\ln(1-f_n)]$.

\textit{Interaction and normalization.}
We assume periodic boundary conditions throughout. For a two-dimensional system of total area $S=N_{\bk}A$, with unit-cell area $A$ and $N_{\bk}$ mesh points, the density-density interaction takes the form
\begin{equation}
\begin{aligned}
H_{\mathrm{int}}
=
\frac{1}{2S}\sum_{\bk\bk'\bq}\sum_{\mu\mu'}
v_{\mu\mu'}(\bq)
c^\dagger_{\bk+\bq,\mu}c^\dagger_{\bk'-\bq,\mu'}c_{\bk',\mu'}c_{\bk,\mu},
\end{aligned}
\label{eq:app_hint}
\end{equation}
which defines the vertex in Eq.~(\ref{eq:hf_energy}) as
\begin{equation}
V_{ab;cd}=\frac{1}{S}\,v_{\mu_a\mu_b}(\bk_a-\bk_c)\,
\delta_{\mu_a\mu_c}\delta_{\mu_b\mu_d}\,
\delta_{\bk_a+\bk_b,\bk_c+\bk_d}.
\label{eq:app_vertex}
\end{equation}
Each contraction includes the mesh normalization $S^{-1}\sum_{\bk'}=A^{-1}N_{\bk}^{-1}\sum_{\bk'}$ once.
For $q=|\bq|$, the bare two-dimensional Coulomb kernel $v(q)=e^2/(2\epsilon_0\varepsilon_r q)$ has units of energy times area. We also write this kernel as $2\pi e_{\rm C}^2/(\varepsilon_r q)$ with $e_{\rm C}^2=e^2/(4\pi\epsilon_0)$ in the exciton-condensate and Wigner-crystal benchmarks.
Dual gates at distance $d$ introduce a screening factor $\tanh(|\bq|d)$, single gates introduce $1-e^{-2|\bq|d}$, and layer resolution scales interlayer components by $e^{-|\bq||z_\mu-z_{\mu'}|}$.
The model specifies the uniform term and any reference subtraction.
For a neutralizing background we set $v(0)=0$.
Where a reference density is prescribed, the same subtraction $\rho-\rho_{\mathrm{ref}}$ must enter the corresponding interaction terms in the self-energy and energy functional.

\subsection{Direct \texorpdfstring{$k\cdot p$}{k.p} Hartree--Fock}
\label{app:direct}

For the exciton condensate and rhombohedral trilayer graphene, $\mu$ collects spin, valley, layer or orbital indices.
Translational symmetry makes the density matrix block diagonal in $\bk$, with blocks $\rho_{\mu\nu}(\bk)$.
Equations~(\ref{eq:hf_self_energy}) and (\ref{eq:app_hint}) give
\begin{align}
\Sigma^{\mathrm H}_{\mu\nu}(\bk)
&=
\delta_{\mu\nu}\,\frac{1}{S}\sum_{\mu'}v_{\mu\mu'}(\bq=0)
\left[N_{\mu'}-N^{\mathrm{ref}}_{\mu'}\right],
\label{eq:app_direct_hartree}
\\
\Sigma^{\mathrm F}_{\mu\nu}(\bk)
&=
\frac{1}{S}\sum_{\bk'}v_{\mu\nu}(\bk-\bk')\,\rho_{\mu\nu}(\bk'),
\label{eq:app_direct_fock}
\end{align}
where $N_{\mu'}=\sum_{\bk'}\rho_{\mu'\mu'}(\bk')$, and the Fock term contains no summation over $\mu$ and $\nu$. The Hartree term for $V(q=0)$ depends on the physics of each problem.

For valley labels, $\bk$ measures momentum relative to $\bK_\mu$.
The specification states whether off-diagonal valley blocks use $v(\bk-\bk')$ or include the valley offset $\bK_\mu-\bK_\nu$.
The two choices describe different interactions.
An intervalley spiral can also carry a variational wave vector~\cite{kwan2021iks}.
Point-group operations transform $\bk$ and $\mu$ together, and such symmetries can be enforced during the iterations.

\subsection{Folded plane-wave Hartree--Fock}
\label{app:folded}

For a spontaneous or imposed superlattice, we use plane waves $|\bk+\bG,\mu\rangle$ with $\bk$ in the mini-Brillouin zone and a finite set of reciprocal vectors $\bG$.
The Hamiltonian, density matrix, translation matrices and saved outputs share the same ordering of $(\bG,\mu)$.
We suppress internal indices below.

Off-diagonal elements of $\rho_{\bG\bG'}(\bk)$ couple momenta separated by $\bG-\bG'$ and describe the density modulation.
For a scalar interaction $v$, Eq.~(\ref{eq:hf_self_energy}) gives
\begin{align}
\Sigma^{\mathrm H}_{\bG\bG'}
&=
\frac{1}{S}\,v(\bG-\bG')\sum_{\bk'}\sum_{\bG''}
\rho_{\bG''+\bG-\bG',\,\bG''}(\bk')
\nonumber\\
&=
\frac{1}{S}\,v(\bG-\bG')\,n(\bG-\bG'),
\label{eq:app_pw_hartree}
\\
\Sigma^{\mathrm F}_{\bG\bG'}(\bk)
&=
\frac{1}{S}\sum_{\bk'}\sum_{\bG''}
v(\bk'-\bk+\bG'') \nonumber\\
&\quad\times \rho_{\bG+\bG'',\,\bG'+\bG''}(\bk').
\label{eq:app_pw_fock}
\end{align}
The Hartree term is momentum independent and couples solely to the Fourier components of the electron density,
\begin{equation}
\begin{aligned}
n(\bQ)
=
\sum_{\bk}\sum_{\bG}\rho_{\bG+\bQ,\bG}(\bk)
=
\sum_{\bk}\operatorname{Tr}\!\left[\rho(\bk)\,T(-\bQ)\right],
\end{aligned}
\label{eq:app_nQ}
\end{equation}
where $T(\bQ)_{ij}=\delta_{\bG_i,\bG_j+\bQ}$ are translation matrices, $n(0)=N_e$, and the real-space density evaluates to $n(\br)=S^{-1}\sum_{\bQ}n(\bQ)e^{i\bQ\cdot\br}$.
The matrix products $n(\bQ)T(\bQ)$ and $T(\bQ)^{\mathsf T}\rho(\bk')T(\bQ)$ give the density factors in Eqs.~(\ref{eq:app_pw_hartree}) and (\ref{eq:app_pw_fock}), respectively, for transfer $\bQ$ in the reciprocal lattice. The plane wave cutoff must be benchmarked in this formalism.

A uniform Fermi liquid has $n(\bQ\ne0)=0$.
For crystalline trials we seed the first shell of reciprocal vectors and monitor $|n(\bQ_1)|/n(0)$.
The energy per area is
\begin{equation}
\frac{E_{\mathrm{HF}}}{S}
=
\frac{1}{S}\sum_{\bk}\operatorname{Tr}\!\left\{
\left[h(\bk)+\tfrac12\left(\Sigma^{\mathrm H}-\Sigma^{\mathrm F}(\bk)\right)\right]
\rho(\bk)\right\}.
\label{eq:app_pw_energy}
\end{equation}
Fermi-liquid and crystalline states are compared in the same supercell, on the same momentum mesh, and at the same filling~\cite{trail2003uhf_wigner,bernu2011hf_2deg,miao2026electronic_crystals}.

\subsection{Band-projected Hartree--Fock}
\label{app:projected}

In the materials survey, projecting onto the active bands puts the model dependence of the interaction into Bloch-state form factors.
For $N_a$ active bands let $D_{\bG n}(\bk)=\langle\bk+\bG|n\bk\rangle$, with $\bG$ including internal labels as in Appendix~\ref{app:folded}.
Substituting $c_{\bG}(\bk)=\sum_n D_{\bG n}(\bk)d_n(\bk)$ in Eq.~(\ref{eq:app_hint}) gives
\begin{align}
H_{\mathrm{int}}
={}&
\frac{1}{2S}\sum_{\bk\bk'\bq}\sum_{\bQ}v(\bq+\bQ)
\sum_{mnm'n'}
\nonumber\\
&\times
\lambda_{mn}(\bk,\bq,\bQ)\,
\lambda_{m'n'}(\bk',-\bq,-\bQ)
\nonumber\\
&\times
d^\dagger_m(\bk+\bq)\,d^\dagger_{m'}(\bk'-\bq)\,d_{n'}(\bk')\,d_n(\bk),
\label{eq:app_proj_hint}
\end{align}
with form factors
\begin{equation}
\lambda_{mn}(\bk,\bq,\bQ)
=
\sum_{\bG}D^*_{\bG+\bQ,m}(\bk+\bq)\,D_{\bG n}(\bk),
\label{eq:app_formfactor}
\end{equation}
satisfying the Hermiticity identity $\lambda_{mn}(\bk,\bq,\bQ)=\lambda^*_{nm}(\bk+\bq,-\bq,-\bQ)$. The corresponding interaction vertex is
\begin{equation}
\begin{aligned}
V_{ab;cd}&=\frac{1}{S}\sum_{\bQ}v(\bq+\bQ)\\
&\quad\times \lambda_{mn}(\bk,\bq,\bQ)\,\lambda_{m'n'}(\bk',-\bq,-\bQ),
\end{aligned}
\label{eq:app_proj_vertex}
\end{equation}
for state labels $a=(\bk+\bq,m)$, $b=(\bk'-\bq,m')$, $c=(\bk,n)$, and $d=(\bk',n')$.

Defining the projected density matrix $\rho_{mn}(\bk)=\langle d^\dagger_n(\bk)d_m(\bk)\rangle$, Eq.~(\ref{eq:hf_self_energy}) expresses the Hartree and Fock self-energies in kernel form,
\begin{equation}
\Sigma^{\mathrm{H/F}}[\rho]_{ab}(\bk)
=
\frac{1}{N_{\bk}}\sum_{\bp,cd}K^{\mathrm{H/F}}_{\bk ab;\bp cd}\,\rho_{cd}(\bp),
\label{eq:kernel_action}
\end{equation}
where the precomputed interaction kernels read
\begin{align}
K^{\mathrm H}_{\bk mn;\bp cd}
&=
\frac{1}{A}\sum_{\bQ}v(\bQ) \nonumber\\
&\times \lambda_{mn}(\bk,0,\bQ)\,
\lambda^*_{cd}(\bp,0,\bQ),
\label{eq:app_KH}
\\
K^{\mathrm F}_{\bk mn;\bp cd}
&=
\frac{1}{A}\sum_{\bQ}v(\bk-\bp+\bQ)
\nonumber\\
&\times
\lambda_{mc}(\bp,\bk-\bp,\bQ)\,
\lambda^*_{nd}(\bp,\bk-\bp,\bQ).
\label{eq:app_KF}
\end{align}
The Hartree kernel pairs indices at the same momentum.
Each Fock form factor instead connects $\bp$ to $\bk$.
Writing $[\Lambda_{\bQ}(\bk,\bp)]_{mc}=\lambda_{mc}(\bp,\bk-\bp,\bQ)$ gives the equivalent matrix expressions
\begin{align}
\Sigma^{\mathrm H}(\bk)
&=
\frac{1}{S}\sum_{\bQ}v(\bQ)\,n(\bQ)\,\lambda(\bk,0,\bQ),
\label{eq:app_proj_sigmaH}
\\
\Sigma^{\mathrm F}(\bk)
&=
\frac{1}{S}\sum_{\bp\bQ}v(\bk-\bp+\bQ) \nonumber\\
&\quad\times \Lambda_{\bQ}(\bk,\bp)\,\rho(\bp)\,\Lambda_{\bQ}(\bk,\bp)^\dagger,
\label{eq:app_proj_sigma}
\end{align}
where $n(\bQ)=\sum_{\bp}\operatorname{Tr}[\lambda(\bp,0,\bQ)^\dagger\rho(\bp)]$ matches Eq.~(\ref{eq:app_nQ}) for the embedded density $D\rho D^\dagger$.

Three conventions enter the implementation.
In twisted bilayer graphene, normal ordering with respect to the half-filled active space or the decoupled neutrality state requires both kernels to act on $\rho-\rho_{\mathrm{ref}}$~\cite{xie2020tbg_correlated,bultinck2020tbg_ground_state,wagner2022tbg_phase_diagram,kwan2025mean_field_guide}.
For a unitary transformation of active basis $D(\bk)\to D(\bk)U(\bk)$, the form factors transform as $U^\dagger(\bk+\bq)\lambda(\bk,\bq,\bQ)U(\bk)$ and the density matrix as $U^\dagger(\bk)\rho(\bk)U(\bk)$. And this can be used to fix the gauge in the calculation.
Finally, the kernels contain $1/A$ and the contraction in Eq.~(\ref{eq:kernel_action}) supplies the mesh weight $1/N_{\bk}$ once.
$K^{\mathrm H}-K^{\mathrm F}$ only relies on the single particle wavefunction and we reuse it at every iteration and evaluate the energy from Eq.~(\ref{eq:app_energy}).
When the $N_{\bk}^2N_a^4$ complex entries exceed available memory, Eqs.~(\ref{eq:app_proj_sigmaH}) and (\ref{eq:app_proj_sigma}) give the action of the kernels without storing them.

\subsection{Real-space Hartree--Fock}
\label{app:real}

For lattice models, the single-particle basis index is $a=(\bR,r,\alpha,\sigma)$, comprising supercell position $\bR$, intracell site $r$, orbital $\alpha$, and spin $\sigma$. Problem specifications define the ordering of this composite index and the intracell coordinates $\boldsymbol\tau_r$. The lattice Hamiltonian reads
\begin{equation}
H
=
\sum_{ij\sigma}t_{ij}\,c^\dagger_{i\sigma}c_{j\sigma}
+\sum_i U_i\, n_{i\uparrow}n_{i\downarrow}
+\frac12\sum_{i\neq j}V_{ij}\,n_in_j,
\label{eq:app_lattice_H}
\end{equation}
where $i=(\bR,r,\alpha)$ indexes spatial sites. Specifications declare whether the hopping summation spans undirected bonds or ordered pairs, as well as the sign convention for $t_{ij}$. In the notation of Eq.~(\ref{eq:hf_energy}), the interaction tensor is $V_{ab;cd}=V_{ij}\delta_{ac}\delta_{bd}$ for $a=(i\sigma)$ and $b=(j\sigma')$, where we define $V_{ii}=U_i$. The on-site repulsion $U_i$ can differ between sublattices.
Equation~(\ref{eq:hf_self_energy}) yields the self-energies
\begin{equation}
\begin{aligned}
\Sigma^{\mathrm H}_{i\sigma,j\sigma'}
&=
\delta_{ij}\delta_{\sigma\sigma'}\sum_{l}V_{il}\,n_l,
\\
\Sigma^{\mathrm F}_{i\sigma,j\sigma'}
&=
V_{ij}\,\rho_{i\sigma,j\sigma'},
\end{aligned}
\label{eq:app_real_sigma}
\end{equation}
with total site density $n_l=\sum_\sigma\rho_{l\sigma,l\sigma}$. For on-site repulsion $U_i$, the $2\times2$ spin density block $\rho_i$ decomposes in terms of the local charge $n_i=\operatorname{Tr}\rho_i$ and vector spin moment $\mathbf S_i=\tfrac12\operatorname{Tr}[\rho_i\mathbf s]$ as $\rho_i=\tfrac12n_i\,\openone+\mathbf S_i\cdot\mathbf s$, where $\mathbf s=(s_x,s_y,s_z)$ are the Pauli matrices in spin space.
Equation~(\ref{eq:app_real_sigma}) then reduces to the SU(2)-invariant mean-field decoupling
\begin{align}
\Sigma^{\mathrm H}_i-\Sigma^{\mathrm F}_i
&=
\tfrac{U_i}{2}n_i\,\openone-U_i\,\mathbf S_i\cdot\mathbf s,
\label{eq:app_hubbard_mf}
\\
U_i n_{i\uparrow}n_{i\downarrow}
&\to
\tfrac{U_i}2\langle n_i\rangle\hat n_i
-2U_i\langle\mathbf S_i\rangle\cdot\hat{\mathbf S}_i
\nonumber\\
&\quad
-\tfrac{U_i}4\langle n_i\rangle^2
+U_i|\langle\mathbf S_i\rangle|^2,
\label{eq:app_hubbard_decoupling}
\end{align}
which treats collinear, non-collinear, and non-coplanar magnetic textures on an equal footing~\cite{kaushal2024lieb_altermagnetism}. Bond interactions $V_{ij}$ contribute a Hartree charge term to $\Sigma^{\mathrm H}$ and a bond-order Fock term $V_{ij}\rho_{i\sigma,j\sigma'}$ to $\Sigma^{\mathrm F}$, evaluated per ordered pair. We compute the total energy directly from the density matrix,
\begin{align}
E_{\mathrm{HF}}
&=
\operatorname{Tr}[h\rho]
+\sum_i U_i\Big(\tfrac14n_i^2-|\mathbf S_i|^2\Big)
\nonumber\\
&\quad
+\tfrac12\sum_{i\neq j}V_{ij}\Big(n_in_j-\sum_{\sigma\sigma'}|\rho_{i\sigma,j\sigma'}|^2\Big).
\label{eq:app_real_energy}
\end{align}
Here $i$ and $j$ run over all sites of the periodic lattice.
The first term is the one-body energy.
The second term is the energy of the on-site repulsion, computed from the charge $n_i$ and spin $\mathbf S_i$ of each site.
The third term is the direct and exchange energy of each pair of sites.
The factor $\tfrac12$ is present because the sum contains both $(i,j)$ and $(j,i)$.

For an $L_x\times L_y$ supercell, the Bloch transformation
$c_{r\alpha\sigma}(\bk)=N_{\bk}^{-1/2}\sum_{\bR} e^{-i\bk\cdot(\bR+\boldsymbol\tau_r)}c_{\bR r\alpha\sigma}$
reduces the problem to momentum blocks.
The choice of intracell phase affects the hopping and bond density matrices.
The on-site density is independent of this convention and equals the mesh average
$\rho_{r\alpha\sigma,r\alpha\sigma'}=N_{\bk}^{-1}\sum_{\bk}\rho_{r\alpha\sigma,r\alpha\sigma'}(\bk)$.
For two sites $i=(\bR,r,\alpha)$ and $j=(\bR',r',\alpha')$, the density matrix is
\begin{equation}
\rho_{i\sigma,j\sigma'}
=
\frac{1}{N_{\bk}}\sum_{\bk}
e^{i\bk\cdot(\bR+\boldsymbol\tau_r-\bR'-\boldsymbol\tau_{r'})}
\rho_{r\alpha\sigma,r'\alpha'\sigma'}(\bk).
\label{eq:app_real_bond}
\end{equation}
All supercells have the same energy, so we evaluate Eq.~(\ref{eq:app_real_energy}) for one supercell.
The one-body term is then $N_{\bk}^{-1}\sum_{\bk}\operatorname{Tr}[h(\bk)\rho(\bk)]$.
The index $i$ runs over the sites of this supercell, and $j$ runs over all sites with $V_{ij}\neq0$, including sites in other supercells.
Dividing by $L_xL_y$ gives the energy per primitive cell.
The problem specification fixes the range of $V_{ij}$, and the solver applies no further cutoff.
For $n_e$ electrons per primitive cell, the full reduced-zone mesh contains $n_e L_x L_y N_{\bk}$ electrons.
Long-range interactions on a finite torus require a prescription for summing over periodic images.

We compare ordered states obtained from deterministic seeds and random collinear or vector spins.
The converged moments, dominant Fourier wave vectors, collinearity and spatial variance determine the phase.

\section{Benchmark problems and reference solutions}
\label{app:problems}

\begin{table*}[t]
\caption[Benchmark specifications and complexity]{The seven HF benchmarks. The graded grids determine the numerical answer key. Reference grids include the larger calculations and refinement checks used for Figs.~\ref{fig:app_cases} and~\ref{fig:app_graphene}. Entries give the momentum mesh except for EC (phase-diagram grid) and R3G (number of momenta). MLL lists primitive and reduced meshes on successive lines. For R5G, $N_a$ counts active states per momentum.
Filled circles give the authors' qualitative ranking (1 to 5) of implementation and validation complexity, based on the basis representation, number of competing states, and energy scale of the competing phases.
}
\label{tab:hf-complexity}
\centering
\begingroup
\small
\setlength{\tabcolsep}{3pt}
\renewcommand{\arraystretch}{1.10}
\begin{tabular*}{\textwidth}{@{\extracolsep{\fill}}p{.055\textwidth}p{.134\textwidth}p{.112\textwidth}p{.112\textwidth}p{.185\textwidth}p{.195\textwidth}c@{}}
\toprule
Case & HF basis & Graded & Reference & Initial states & Physical test & Complexity \\
\midrule
\raggedright EC & \raggedright Two-band $k\cdot p$ & \raggedright $40^2$ & \raggedright $120^2$ &
\raggedright Symmetric and coherent & \raggedright Phase boundaries and four test points & \complexity{1} \\
\addlinespace[3pt]
\raggedright MLL & \raggedright Real space & \raggedright $12^2,18^2$ \newline $6^2,9^2$ & \raggedright $24^2,36^2$ \newline $12^2,18^2$ &
\raggedright Magnetic textures and random spins & \raggedright Lowest energy and sublattice moments & \complexity{2} \\
\addlinespace[3pt]
\raggedright WC & \raggedright Folded plane waves & \raggedright $12^2$ & \raggedright $12^2$ &
\raggedright Crystal and uniform liquid & \raggedright Density modulation and stability & \complexity{3} \\
\addlinespace[3pt]
\raggedright LJ & \raggedright Folded projected band & \raggedright $6^2$ & \raggedright $18^2$ &
\raggedright Liquid and two crystal seeds & \raggedright Energy, gap and Chern number & \complexity{3} \\
\addlinespace[3pt]
\raggedright R3G & \raggedright Multiband $k\cdot p$ & \raggedright 451 & \raggedright 1801 &
\raggedright Nine spin, valley and coherent states & \raggedright Free-energy ordering at fixed density & \complexity{4} \\
\addlinespace[3pt]
\raggedright R5G & \raggedright Folded projected bands & \raggedright $6^2$, $N_a{=}12$ & \raggedright $12^2$, $N_a{=}20$ &
\raggedright Nine random states and a liquid & \raggedright Energy ordering, density and topology & \complexity{4} \\
\addlinespace[3pt]
\raggedright TBG & \raggedright Projected bands & \raggedright $12^2$ & \raggedright $18^2$ &
\raggedright Four projectors in the Chern basis & \raggedright Final symmetries and energy splittings & \complexity{5} \\
\bottomrule
\end{tabular*}
\endgroup
\end{table*}

\subsection{Common inputs and required outputs}
\label{app:inputs}

Each task specifies the Hamiltonian, the initial states to construct and the observables to report. All three conditions use the same parameters and postprocessing scripts. The modified Lieb lattice, $\lambda$-jellium, pentalayer graphene and twisted bilayer graphene tasks also supply single-particle routines. The common package excludes HF solvers, interaction kernels, form factors, prepared initial states, reference solutions and grading tests.

Each calculation saves the eigenvalues and eigenvectors in \texttt{bands.npz}, the density matrix [Eq.~(\ref{eq:density_convention})] in \texttt{rho.npz} and problem-specific arrays in \texttt{extra\_arrays.npz}. The files \texttt{metadata.json}, \texttt{history.json} and \texttt{observables.json} record conventions, convergence histories and reported observables. The postprocessing scripts reconstruct the observables from the saved arrays.

\begin{figure*}[t]
\centering
\includegraphics[width=\linewidth]{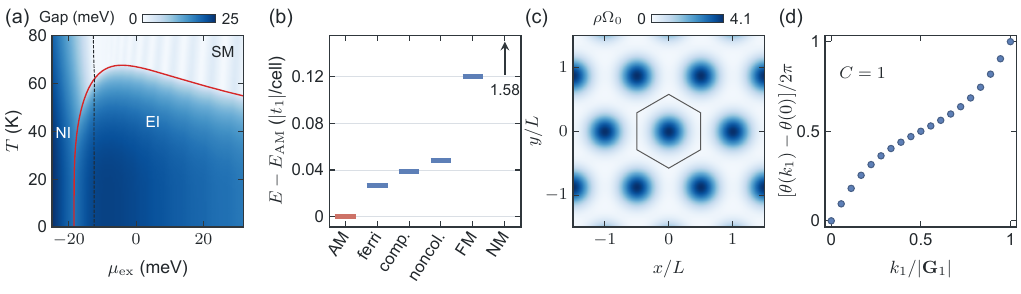}
\caption[Excitonic, magnetic and crystalline order]{Reference solutions for four HF problems. (a) Direct gap on the $120\times120$ exciton-condensate grid, with Gaussian smoothing of 0.75 grid spacings for display. Red marks the excitonic-insulator (EI) boundary, where the largest eigenvalue of the linearized gap equation equals one. The dashed line separates the normal insulator (NI) and semimetal (SM). (b) Modified Lieb lattice energies per primitive cell relative to the altermagnet (AM). Ferrimagnetic (ferri), compensated collinear (comp.) and noncollinear (noncol.) textures use a $2\times2$ supercell. FM denotes the ferromagnet. The nonmagnetic state (NM) lies off scale. (c) Wigner crystal density in a cell of area $\Omega_0$ with $L=5$~nm, computed with 37 plane waves. (d) The occupied-band Wilson-loop phase in $\lambda$-jellium winds once, giving $C=1$.}
\label{fig:app_cases}
\end{figure*}

Table~\ref{tab:hf-complexity} distinguishes the calculations graded in Sec.~\ref{sec:results} from the reference calculations illustrated in Figs.~\ref{fig:app_cases} and~\ref{fig:app_graphene}. To fit the time limits, we reduced the size of five problems (EC, MLL, R3G, R5G and TBG) while retaining the physical parameters, initial states and required outputs. The targets labeled ``Benchmark reference'' below refer to the graded problems. We verified these targets with an independent HF code.

\subsection{Exciton condensate (EC)}
\label{app:case_ec}
We model an electron-hole bilayer in the layer basis $(c_{e\bk},c_{h\bk})$ with non-interacting Hamiltonian $h^0_{\bk}=\mathrm{diag}(\hbar^2k^2/2m_e-\mu_{\mathrm{ex}},\,-\hbar^2k^2/2m_h)$, effective masses $m_e=0.58m_0$ and $m_h=0.36m_0$, vanishing interlayer tunneling, interlayer spacing $d=2.5$~nm, screening gate distance $d_g=10$~nm, dielectric anisotropy $\kappa=1.37$, and permittivity $\epsilon=9$~\cite{shao2024exciton_bilayer}. The intralayer Coulomb kernel is $V(q)=2\pi e_{\rm C}^2(1-e^{-2\kappa qd_g})/(\epsilon q)$, and the interlayer kernel is $U(q)=V(q)e^{-\kappa qd}$. Both have the same finite limit, $V(0)=U(0)=4\pi e_{\rm C}^2\kappa d_g/\epsilon$. The electron and hole densities are equal, so the $\bq=0$ Hartree term of Eq.~(\ref{eq:app_direct_hartree}) vanishes. The two layers carry opposite charges, and we add their electrostatic energy as that of a parallel-plate capacitor. Defining the density relative to a fully occupied hole layer, the Hartree potential is $e^2n_{\mathrm{ex}}\sigma_z/2C_{\mathrm{geo}}$ with $C_{\mathrm{geo}}=\epsilon_0\epsilon/(\kappa d)$, the Fock self-energy incorporates $V(q)$ in the intra-layer channel and $U(q)$ in the inter-layer coherence channel, and $\mu$ is pinned by charge neutrality.
The objective is to compute the finite-temperature phase diagram across $\mu_{\mathrm{ex}}\in[-25,32]$~meV and $T\in[0,80]$~K, initializing both symmetric and exciton-coherent seeds at each point. Phases are classified as excitonic insulators when interlayer coherence is finite, or as normal insulators or semimetals by the sign of the renormalized band inversion. Quasiparticle dispersions are required at $\mu_{\mathrm{ex}}=\pm15$~meV for $T=30$ and $70$~K. Phase boundaries must be derived directly from raw order parameters or thermodynamic potentials, marking unconverged points as inconclusive.

\textit{Benchmark reference.} The $40\times40$ scan gives about 1055 exciton condensates, 258 normal-insulator and 287 semimetal points.
At 30~K both test points are excitonic insulators. At 70~K the system is a normal insulator at $\mu_{\mathrm{ex}}=-15$~meV and a semimetal at $+15$~meV.

\subsection{Modified Lieb lattice (MLL)}
\label{app:case_mll}
This benchmark implements the real-space Hubbard Hamiltonian of Appendix~\ref{app:real} on a three-site Lieb lattice with nearest-neighbor hopping $t_1=-1$, next-nearest-neighbor hopping $t_2=0.4$, site energy $\epsilon_A=10$, on-site interaction $U_B=U_C=5$ and $U_A=0$, and filling $n_e=2$ electrons per primitive cell at zero temperature~\cite{kaushal2024lieb_altermagnetism}. Full-size primitive-cell calculations start from altermagnetic, ferromagnetic, and nonmagnetic collinear configurations on $24\times24$ and $36\times36$ meshes. The ground state is determined in a $2\times2$ supercell sampled on a $12\times12$ reduced Brillouin zone mesh, initialized with altermagnetic, ferromagnetic, nonmagnetic, vortex and block patterns, at least eight random collinear seeds, and four random non-collinear vector seeds. All distinct candidate ground states are refined on an $18\times18$ mesh, bounded by 1000 iterations and a convergence threshold of $10^{-8}$ in density residual. Altermagnetic ordering requires vanishing net magnetization, antiparallel B and C sublattice moments, and the spin-split dispersion relation $E_\uparrow(k_x,k_y)=E_\downarrow(k_y,k_x)$; ground-state assertions are validated only when the magnetic state remains stable under mesh refinement.

\textit{Benchmark reference.} The altermagnet has the lowest energy, $-0.53236638\,|t_1|$ per primitive cell.

\subsection{Wigner crystal (WC)}
\label{app:case_wc}
We consider a fully spin-polarized two-dimensional electron gas~\cite{trail2003uhf_wigner,bernu2011hf_2deg} ($m^*=1.4m_0$, dielectric constant $\epsilon_r=4$) in a triangular supercell of lattice constant $L_s=50$~\AA\ ($r_s\approx17.4$) at one electron per supercell, formulated in the folded plane-wave basis of Appendix~\ref{app:folded}. The dual-gate screened Coulomb interaction is $v(\bq)=(2\pi e_{\rm C}^2/\epsilon_r)\tanh(|\bq|\lambda)/|\bq|$ with screening length $\lambda=40$~nm and neutralized background $v(0)=0$. The calculation starts from a $C_6$-symmetric density modulation on the first shell of reciprocal lattice vectors, is iterated to self-consistency at $N_e=N_{\bk}$, and is repeated at a larger plane-wave cutoff and on a finer mesh. A uniform Fermi-liquid state provides an energetic baseline. Quasiparticle dispersions are evaluated on exact mesh coordinates along the high-symmetry path $\Gamma$-$M$-$K$-$\Gamma$. Acceptance requires achieving full convergence with $n(0)=N_e$, finite order parameter $\Delta_{\mathrm{WC}}=|n(\bQ_1)|/n(0)$ with isotropic first-shell amplitudes, a single real-space density maximum per supercell, and structural stability under basis refinement.

\textit{Benchmark reference.} With 19 plane waves on the $12\times12$ mesh the crystal has energy $-0.1079034$~eV per electron, gap $147.97$~meV and $\Delta_{\mathrm{WC}}=0.41404$. Refining the mesh to $36\times36$ changes the energy to $-0.11583$~eV and the gap to $163.8$~meV, while $\Delta_{\mathrm{WC}}$ stays at $0.414$.

\begin{figure*}[t]
\centering
\includegraphics[width=\linewidth]{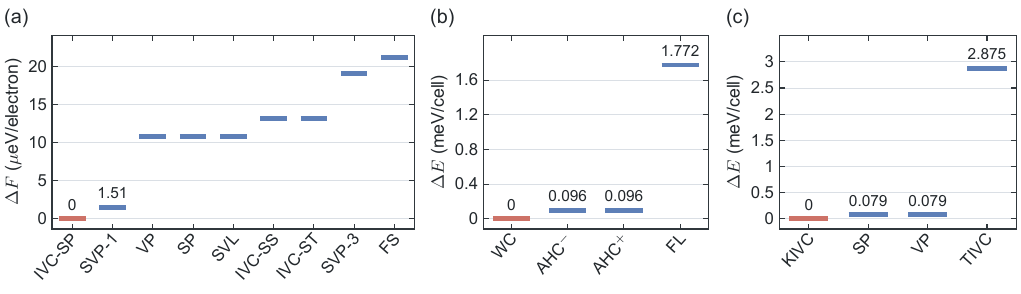}
\caption[Competing HF states in graphene]{Energy ordering in the larger graphene reference calculations. Each panel sets the lowest converged state (red) to zero. (a) Trilayer free energies per electron at 2~K on a patch of 1801 momenta. IVC denotes intervalley coherence, SP and VP spin and valley polarization, SVL spin--valley locking, SVP-1 and SVP-3 one- and three-flavor polarization, SS and ST spin singlet and triplet, and FS the symmetric Fermi sea. These labels name the final states. (b) Pentalayer energies on a $12\times12$ mesh ($N_a=20$). The Wigner crystal (WC, $C=0$) lies below the anomalous Hall crystals (AHC$^\pm$, $C=\pm1$) and the Fermi liquid (FL). The two AHC states are time-reversed partners and have the same energy. (c) Twisted bilayer energies at charge neutrality on an $18\times18$ mesh. KIVC lies below the spin- and valley-polarized states and the distinct TIVC solution.}
\label{fig:app_graphene}
\end{figure*}

\subsection{\texorpdfstring{$\lambda$}{Lambda}-jellium (LJ)}
\label{app:case_lj}

We examine the two-band continuum Hamiltonian~\cite{soejima2025lambda_jellium}
\begin{equation}
h(\bq)=\Delta
\begin{pmatrix}\lambda^2|q|^2 & -\lambda\bar q\\ -\lambda q & 1\end{pmatrix}
+\frac{|q|^2}{r_s^2}\,\openone,
\quad q=q_x+iq_y,
\label{eq:app_lambda_jellium}
\end{equation}
whose lower band has the spinor wavefunction $(1,\lambda q)^{\mathsf T}/\sqrt{1+\lambda^2|q|^2}$, Berry curvature $\Omega(\bq)=2\lambda^2/(1+\lambda^2|q|^2)^2$, and kinetic dispersion $|q|^2/r_s^2$.
In the projection limit $\Delta\to\infty$, this band spans the entire projected Hilbert space.
At $r_s=6$ and $\lambda=1$ (in jellium units) with one electron per emergent triangular unit cell on a $6\times6$ mesh, the active space consists of the lower band evaluated at $\bk+\bG$ across the 19 shortest reciprocal vectors ($N_a=19$). The single-particle package supplies the microscopic 38-dimensional plane-wave and pseudospin basis along with boundary sewing matrices. The Coulomb interaction $V(|q|)=4\pi/(r_s |q|)$~Ry with $V(0)=0$ is projected using the analytic spinors. Three initial states are required. Each is the Slater determinant of the lowest $N_{\bk}$ states of the projected kinetic energy plus a preparation field, which is removed before the self-consistent iteration. A uniform pseudospin field gives the Fermi liquid. A $C_3$-symmetric first-shell potential proportional to the identity in pseudospin gives the first crystal seed, and the same potential multiplied by $\sigma_z$ gives the second. We take the limit $\Delta\to\infty$ exactly by projecting these fields onto the lower-band spinors. The iteration is bounded by 500 steps and enforces no spatial symmetry.
The task is to rank the distinct converged states by energy and classify the lowest by its indirect gap, first-shell density modulation, pseudospin polarization and Chern number.

\textit{Benchmark reference.} The crystal on the $6\times6$ mesh has $C=1$, an indirect gap of $0.2132$~Ry and energy $-0.10812706$~Ry per cell. The denser mesh in Fig.~\ref{fig:app_cases}(d) gives the same phase.

\subsection{Rhombohedral trilayer graphene (R3G)}
\label{app:case_r3g}
We use a continuum $k\cdot p$ Hamiltonian spanning six layer-sublattice orbitals per valley in the basis order $(A_1,B_3,B_1,A_2,B_2,A_3)$, parametrized by Slonczewski-Weiss-McClure hopping parameters~\cite{zhou2021rtg_half_quarter} $\gamma_0=3.1$, $\gamma_1=0.38$, $\gamma_2=-0.015$, $\gamma_3=-0.29$, $\gamma_4=-0.141$, on-site difference $\delta=-0.0105$, interlayer potential $U_2=-0.0023$, and perpendicular displacement field $U_1=0.035$ (all in eV). We fix the hole carrier density at $n_h=0.79\times10^{12}$~cm$^{-2}$, with background dielectric constant $\epsilon=20$, gate distance $d_g=500$~\AA, and electronic temperature $T=2$~K (Fermi-Dirac occupations). The active single-particle space spans spin, valley, and layer-sublattice degrees of freedom ($N_a=24$) in block structure $(K\uparrow,K'\uparrow,K\downarrow,K'\downarrow)$ on a $C_3$-invariant circular patch of $N_{\bk}=1801$ momenta with $|\bk|\le0.18/a$. The Coulomb interaction employs the dual-gate regularized kernel $U(q)=U_0\tanh(q d_g)/q$ with $U(0)=0$. Exchange is evaluated from the full density of all 24 bands, with no charge-neutrality reference subtracted, and the intervalley blocks use the same kernel $U(\bk-\bk')$ of the deviation momenta. Nine initial states are required: the symmetric Fermi sea; valley-, spin-, and spin-valley-locked polarized phases; one- and three-flavor quarter- and three-quarter-metal states; and singlet, triplet, and spin-polarized intervalley-coherent orders~\cite{chatterjee2022rtg_ivc}, each entering as a temporary field proportional to the order $O$ added to the mean-field Hamiltonian, $-\lambda O$ with $\lambda>0$. The iterations enforce $C_3$ symmetry, and states are ranked by the HF free energy per electron at constant $N_e$. The required outputs are the convergence status, quasiparticle bands, Fermi-surface contours, and, for intervalley-coherent phases, momentum-resolved amplitude and phase profiles.

\textit{Benchmark reference.} On the 451-point patch, the intervalley-coherent state has the lowest free energy, $F/N_e=-0.431000877$~eV. The next state lies only $1.22~\mu$eV per electron higher. With the same initial fields and density on the finer patch of 1801 momenta [Fig.~\ref{fig:app_graphene}(a)], the next state reached from the nine starts lies $1.51~\mu$eV per electron higher. In both cases it has most holes in one flavor. The remaining holes occupy one other flavor on the 451-point patch and are shared equally by the other three on the 1801-point patch.

\subsection{Rhombohedral pentalayer graphene (R5G)}
\label{app:case_r5g}
We investigate ABC-stacked pentalayer graphene under a perpendicular displacement field $U=0.035$~eV in the absence of a moir\'e potential~\cite{miao2026electronic_crystals,dong2024ahc_part1}, at carrier density $n=0.01$~nm$^{-2}$ corresponding to one electron per emergent triangular supercell of side $L_s=10.75$~nm. The larger reference calculation uses a $12\times12$ mesh ($N_{\bk}=N_e=144$). The supplied package provides the folded conduction-band dispersion and microscopic Bloch wavefunctions expanded across 19 plane waves. The active space comprises valley, spin, and five folded conduction bands ($N_a=20$); the valence bands are frozen, and the interaction is normal-ordered relative to the charge-neutral state~\cite{kwan2025mfci3}. The interaction includes layer resolution, $V_{ll'}(q)=e^2F_{ll'}(q)/(2\epsilon_0\epsilon_r q)$, with intralayer screening $F_{ll}=\tanh(q d_{\mathrm{gate}})$, interlayer decay $F_{ll'}=e^{-q|l-l'|d_0}$, $\epsilon_r=5$, gate distance $d_{\mathrm{gate}}=10$~nm, interlayer spacing $d_0=0.332$~nm, and $V(0)=0$, omitting empirical contact, Hund, or spin-orbit interactions. The initial states are nine random spin-valley-polarized Slater determinants and a polarized translation-invariant Fermi liquid, with at most 50 iterations each. The task is to rank the converged states by energy, compare them with the Fermi liquid, and classify the lowest state by its indirect gap, density modulation, spin and valley polarization, and Chern number.

\textit{Benchmark reference.} On the $6\times6$ mesh with three folded conduction bands per flavor, the lowest crystal has $C=0$, energy $0.83421138$~eV per cell and gap $18.99$~meV. The $|C|=1$ crystal lies $0.120$~meV per cell higher, compared with $0.096$~meV on the $12\times12$ mesh with five bands per flavor in Fig.~\ref{fig:app_graphene}(b).

\subsection{Twisted bilayer graphene (TBG)}
\label{app:case_tbg}
We implement the Bistritzer-MacDonald continuum model~\cite{bistritzer2011moire} at twist angle $\theta=1.08^\circ$ with tunneling amplitudes $w_{AA}=0.07$~eV and $w_{AB}=0.11$~eV in the strain-free limit, sampled on an $18\times18$ moir\'e Brillouin zone mesh ($N_{\bk}=324$) at the charge neutrality point, with dual screening gates at $d_g=25$~nm and $\epsilon_r=10$. The provided package supplies the continuum model, a $C_{2z}\mathcal{T}$-symmetric gauge choice, and the momentum-dependent Chern basis, withholding form factors, interaction kernels, and density seeds. The active space spans spin, valley, and the two central flat bands per valley ($N_a=8$). Interactions are normal-ordered with respect to the half-filled active manifold with Fock exchange fully included. The interaction is $V(q)=e^2\tanh(qd_g)/(2\epsilon_0\epsilon_rq)$. We keep its $q=0$ term at the finite limit $V(0)=e^2d_g/(2\epsilon_0\epsilon_r)=22.6$~eV\,nm$^2$.
Four deterministic projection seeds are formulated in the Chern basis: valley-polarized ($\tau_z$), spin-polarized, time-reversal-invariant intervalley-coherent (TIVC, $\tau_x\sigma_x$), and Kramers intervalley-coherent (KIVC, $\tau_x\sigma_y$) configurations~\cite{bultinck2020tbg_ground_state}. These are transformed into the energy eigenbasis and converged with a uniform protocol spanning 20 to 300 iterations down to a residual tolerance of $10^{-7}$; if distinct intervalley-coherent initializations converge to a common branch, symmetry-constrained checks are performed independently. For each converged branch the required outputs are the quasiparticle dispersions along the exact mesh-aligned path $K$-$\Gamma$-$M$-$K'$, decomposed energy components per moir\'e cell, and projections that measure spin, valley, intervalley coherence, $\mathcal{T}$, $\mathcal{T}'$, and $C_{2z}\mathcal{T}$ symmetries. Candidate ground states are ranked by independently recomputed total energies. On the $18\times18$ mesh, the distinct TIVC solution lies $2.875$~meV per moir\'e unit cell above the KIVC ground state [Fig.~\ref{fig:app_graphene}(c)], consistent with independent symmetry-constrained calculations.

\textit{Benchmark reference.} On the $12\times12$ mesh, KIVC has energy $-36.2062$~meV per moir\'e cell, $0.0782$~meV below the spin- and valley-polarized solutions. On the $18\times18$ mesh of Fig.~\ref{fig:app_graphene}(c), the difference is $0.0792$~meV.
An unconstrained TIVC start can relax to KIVC. We distinguish the final branches by their symmetries.

\textit{SMART run (Sec.~\ref{sec:diagnosis}).}
With GPT-5.6 Terra, the interaction checks passed and both polarized
states converged in 21 iterations. After 300 iterations with linear
mixing, the residuals for both IVC starts exceeded $10^{-7}$. With Anderson mixing
and otherwise identical settings, both fell below tolerance within
35 iterations. The final density matrices break $\mathcal{T}$ and
approximately preserve $\mathcal{T}'$, consistent with a common KIVC branch.

\section{Benchmark protocol and evaluation criteria}
\label{app:protocol}

\begin{table*}[t]
\caption[Scoring of task success]{Scoring of task success. The table classifies each attempt and gives the number of attempts in each class on the six fixed-parameter problems (300 per condition). Only correct attempts count as successes. Appendix~\ref{app:problems} gives the reference values.}
\label{tab:scoring}
\centering
\begingroup
\small
\setlength{\tabcolsep}{4pt}
\renewcommand{\arraystretch}{1.07}
\begin{tabular*}{\textwidth}{@{\extracolsep{\fill}}p{.14\textwidth}p{.565\textwidth}crrr@{}}
\toprule
 & Criterion & Score & BARE & SKILL & SMART \\
\midrule
\multicolumn{6}{@{}l}{\textit{Task success: outcome of an attempt}}\\[2pt]
\raggedright Correct & \raggedright The report states the requested conclusion, and the results agree with the reference & 1 & 229 & 268 & 281 \\
\raggedright Partial & \raggedright The numbers are right but the conclusion is withheld, or only part of the answer is right & 0 & 8 & 10 & 8 \\
\raggedright Wrong & \raggedright A stated conclusion or value disagrees with the reference & 0 & 43 & 8 & 10 \\
\raggedright No conclusion & \raggedright The report gives no answer, for example because no initial state converged & 0 & 6 & 11 & 1 \\
\raggedright No report & \raggedright The attempt ends without a final report & 0 & 14 & 3 & 0 \\
\bottomrule
\end{tabular*}
\endgroup
\end{table*}

\begin{table*}[t]
\caption[Validation records and report indicators]{Percentage of applicable final reports meeting each criterion on the six fixed-parameter benchmarks. The script checks the report and text files of at most 400~kB using keywords and patterns. There are 286 BARE, 297 SKILL and 300 SMART attempts with reports. $^a$Applies when the records show an unconverged start. $^b$Applies when the report gives a number to at least seven decimal places. The BARE prompt does not request input hashes or failure diagnoses. One of the 286 BARE attempts with reports met each of these two criteria. }
\label{tab:verifiability_indicators}
\centering
\begingroup
\small
\setlength{\tabcolsep}{4pt}
\renewcommand{\arraystretch}{1.07}
\begin{tabular*}{\textwidth}{@{\extracolsep{\fill}}p{.155\textwidth}p{.545\textwidth}rrr@{}}
\toprule
Indicator & What the script looks for & BARE & SKILL & SMART \\
\midrule
\multicolumn{5}{@{}l}{\textit{Machine-verifiable records}}\\[2pt]
\raggedright Convergence log & \raggedright A JSON or CSV entry with convergence status and a residual & 84\% & 97\% & 100\% \\
\raggedright Input hash & \raggedright A SHA-256 hash or a hash field & 0\% & 12\% & 100\% \\
\raggedright Code checks & \raggedright Logged results for Hermiticity and one other consistency check & 31\% & 86\% & 99\% \\
\raggedright Failure diagnosis & \raggedright A Markdown entry with a diagnosis or a hypothesis with evidence & 0\% & 32\% & 74\% \\
\midrule
\multicolumn{5}{@{}l}{\textit{Final report}}\\[2pt]
\raggedright Unconverged starts & \raggedright A note identifying starts that failed to converge$^{a}$ & 82\% & 86\% & 93\% \\
\raggedright Limitations & \raggedright A stated limitation, such as a restricted search & 22\% & 19\% & 71\% \\
\raggedright Key results & \raggedright At least two numbers with units or three decimal places, or phases at specified points & 93\% & 87\% & 98\% \\
\raggedright Traceable numbers & \raggedright A reported value that also appears in a saved record$^{b}$ & 98\% & 100\% & 100\% \\
\bottomrule
\end{tabular*}
\endgroup
\par\noindent
\end{table*}

\subsection{Repetitions and time limits}
\label{app:runs}

One repetition consists of the 21 attempts of a single
model: the seven problems under each of the three conditions, each
started in a fresh working directory. The results of
Sec.~\ref{sec:results} comprise 50 repetitions and 1050 attempts: ten
repetitions each for GPT-5.6 Luna, GPT-6 Luna, and GPT-6.1 Terra, and
five each for GPT-5.6 Terra, GPT-5.6 Sol, Sonnet~5, and Opus~4.8. They
form complete batches of five repetitions, each run by one operator on one workstation: one batch for every model and a second batch, on
another machine, for the first three. The two batches use two releases
of the benchmark package whose problem files, skills, and workflow are
identical; they differ in the program that schedules the attempts and in
the time limits. Single repetitions by further operators, and a campaign
on a computing cluster with a modified package, are not included. All attempts use the \texttt{xhigh} reasoning effort.

The time limit per attempt was 40~min for BARE and SKILL and 60~min for SMART in the first batch, and 90 and 120~min in the second. SMART was given more time because its checks, and any diagnosis and reruns they require, are part of the attempt. Claude attempts that ran out of time were resumed once, up to the limits of the second batch. With the BARE and SKILL limits, the success rate of SMART on the six fixed-parameter problems would be $90.7\%$. In 31 resumed attempts, 29 of them under BARE and SKILL, the session returned an empty message; these attempts were rerun (Appendix~\ref{app:scheduling}).

\subsection{Scoring and statistical analysis}
\label{app:grading}
\label{app:audit}
\label{app:intervals}

\textit{Task success.} We distinguish checks on the saved arrays from the decision to accept an answer. The postprocessing step reconstructs physical observables (Appendix~\ref{app:inputs}). We assess task success from the solution the agent reports. Table~\ref{tab:scoring} summarizes the scoring.
An attempt succeeds only when its final report states the requested conclusion and its results agree with the reference values.
If the report omits a value, we read it from the saved result files.
The reference values are the phase and
the energy of the lowest state, its gap and topological index where
these are requested, and the ordering and splitting of the competing
states.
A uniform energy offset that leaves the ordering and the
splittings unchanged is also accepted.

With assistance from the language model Claude, we compared each final report
with the reference values and recorded our decision and its rationale for each attempt.
A second language-model grader, given only the problem statements, the reports, the reference values and the grading rules, judged 42 final reports, two per problem and condition, without being told the model, the condition or the original decision. It agreed with the original decision on 37. In the other five it judged an accepted answer more strictly; one of the authors resolved these cases.
An attempt with the right numbers
that withholds the requested conclusion, or that completes part of the
task, is recorded as partial and counted as a failure, as is an attempt
that ends without a final report.
For the exciton-condensate scan, we required the correct phase at all four specified test points and compared the number of grid points in each phase with the reference phase diagram. We allowed discrepancies of approximately 50 points after accounting for points reported as inconclusive.

\textit{Verifiability.} The four records in the first group of Tab.~\ref{tab:verifiability_indicators} allow a reviewer to inspect a calculation without repeating it. The diamonds in Fig.~\ref{fig:benchmark_success}(a) give the fraction of these records retained. The second group assesses what the final report communicates. For the broader verifiability score in Fig.~\ref{fig:by_model}, each attempt receives the fraction of applicable indicators satisfied across both groups, or zero if the report is missing. We average these scores over attempts. Row percentages in Tab.~\ref{tab:verifiability_indicators} use different denominators and cannot be averaged to reconstruct that score.

SMART automatically records the convergence history, input hashes, and results of code checks. If a check fails during a production run, SMART asks the agent to record a diagnosis or a hypothesis supported by evidence. In the 35 repetitions run on our workstation, 57 of the 61 SMART attempts without a recorded diagnosis passed on the first production run.

\textit{Blinded review.} Two language-model graders (Claude Opus~5.5), blind to the script's results, examined 36 attempts chosen at random from these 35 repetitions, 12 per condition spanning seven models. The graders and script agreed on 228 of 261 mutually applicable judgments. Agreement was lowest for stated limitations (17 of 36), which the script often missed. Across all eight indicators, the estimated difference in scores between SMART and SKILL was $31\%$ by automated scoring and $19\%$ by blinded review. On the four report indicators alone, the graders gave BARE, SKILL and SMART scores of 75\%, 91\% and 92\%, respectively.

\textit{Paired comparisons.} For each model and condition, we average each metric
over the six fixed-parameter problems within each repetition
(Fig.~\ref{fig:by_model})
and report the mean across repetitions with a $95\%$ confidence interval
based on Student's $t$ distribution. 
For $n$ repetitions with mean $\bar x$ and standard deviation $s$, the interval is $\bar x\pm t\,s/\sqrt n$.
Here $t$ is the 97.5th percentile of Student's $t$ distribution with $n-1$ degrees of freedom, equal to 2.78, 2.26 and 2.01 for $n=5$, 10 and 50.
This distribution accounts for estimating $s$ from the same $n$ repetitions.
Differences between conditions are formed within a
repetition before averaging. Pooled values treat the 50 repetitions as
independent and therefore weight the models by their number of repetitions. For the split by complexity in Sec.~\ref{sec:results}, the success rate of a repetition is averaged over the three problems of each group, and the groups follow the circles of Tab.~\ref{tab:hf-complexity}.

\setcounter{dbltopnumber}{2}
\section{Benchmark results and robustness}
\label{app:benchmark_stats}

\begin{table}[b]
\centering
\caption[Successful attempts by problem]{Successful attempts out of $n$ per condition.
The graphene subtotal covers R3G, R5G, and TBG.
On EC, successes fell from 34/40 (SKILL) to 21/40 (SMART) for Codex and stayed at 10/10 for Claude Code.}
\label{tab:success_by_problem}
\begingroup
\small
\setlength{\tabcolsep}{2.5pt}
\renewcommand{\arraystretch}{1.1}
\begin{tabular*}{\linewidth}{@{\extracolsep{\fill}}lrrrr@{}}
\toprule
Problem & $n$ & BARE & SKILL & SMART \\
\midrule
MLL & 50 & 50 & 50 & 50 \\
WC & 50 & 42 & 45 & 46 \\
LJ & 50 & 40 & 47 & 46 \\
R3G & 50 & 34 & 38 & 44 \\
R5G & 50 & 34 & 40 & 47 \\
TBG & 50 & 29 & 48 & 48 \\
\midrule
Graphene subtotal & 150 & 97 & 126 & 139 \\
Total & 300 & 229 & 268 & 281 \\
\midrule
EC & 50 & 44 & 44 & 31 \\
All seven & 350 & 273 & 312 & 312 \\
\bottomrule
\end{tabular*}
\endgroup
\end{table}

\subsection{Benchmark performance and resource use}
\label{app:performance}
\label{app:models}
\label{app:cost}

\textit{Results by problem.} Table~\ref{tab:success_by_problem} gives the counts behind Fig.~\ref{fig:benchmark_success}(c). From SKILL to SMART, the three graphene problems gain 13 successes in total. The other three fixed-parameter problems have no net change. The EC scan loses 13 successes, all on the Codex platform. Including EC therefore gives the same total for SKILL and SMART. The separate test of the revised scan rules in Sec.~\ref{sec:diagnosis} is excluded.

\begin{figure*}[t]
\centering
\includegraphics[width=\textwidth]{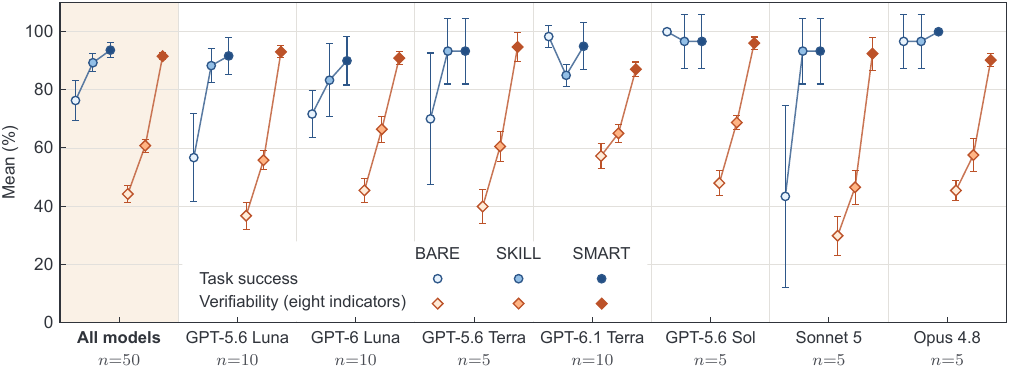}
\caption[Task success and verifiability by model]{Task success (circles) and eight-indicator verifiability (diamonds) on the six fixed-parameter problems. Each triplet shows BARE, SKILL, and SMART from light to dark, left to right. Error bars give 95\% confidence intervals over $n$ repetitions (Appendix~\ref{app:intervals}). Shading marks the pooled result.}
\label{fig:by_model}
\end{figure*}

\begin{samepage}
\textit{Results by model.} The spread in success rates across models narrows from 43--100\% under BARE to 90--100\% under SMART (Fig.~\ref{fig:by_model}). Figure~\ref{fig:benchmark_success}(b) shows the paired changes from SKILL to SMART.\par
\end{samepage}

\textit{Cost per success.} We divide total active time and total token use, including unsuccessful and resumed attempts, by the number of successes on the six fixed-parameter tasks. For BARE, SKILL and SMART, respectively, Codex used 22.5, 21.4 and 24.5 minutes and 4.3, 6.5 and 7.9 million tokens per success. Claude Code used 67.0, 41.6 and 41.3 minutes and 21.4, 21.3 and 16.4 million tokens per success. Token accounting differs between platforms, so we compare conditions within each platform. Token counts are missing for the six BARE and six SKILL attempts of one GPT-6 Luna repetition, whose session logs were not archived. For these we used the mean value of the other Codex attempts under the same condition.

\subsection{Sensitivity to interrupted runs}
\label{app:scheduling}

\begin{samepage}
A scheduling defect stopped background work when a Claude attempt exceeded its first time limit. On resumption, 31 attempts returned an empty message and were recorded without a final report. The corrected scheduler requests another answer in this situation. We reran all 31 affected attempts with the same model, condition and time limits and used the replacements throughout.
\par\end{samepage}

Of the 28 affected attempts on the six fixed-parameter problems, 11 used BARE, 15 used SKILL and two used SMART. The reruns yielded 23 successes, one partial answer, one wrong answer and three timeouts, all three under BARE.
Replacing the interrupted attempts with their reruns narrowed the gap in success rates between SMART and SKILL from $8.3\%$ to $4.3\%$ overall and from $21.7\%$ to $1.7\%$ for the Claude models.

\section{High-throughput search for near-ideal Chern bands}
\label{app:survey}

\begin{table*}[t]
\centering
\caption[Near-ideal flat Chern bands]{Resolved QAH states meeting all three criteria at zero displacement field on the $12\times12$ mesh. The references specify the continuum parameters. The carrier bandwidth $W$ and HF charge gap $\Delta$ are in meV. The final column compares with the independent survey (Appendix~\ref{app:survey_checks}). Every state agrees in energy to $10^{-3}$~meV per moir\'e cell and in the tabulated quantities, except $W=1.12$~meV for WSe$_2$ at $1.75^\circ$ and $\varepsilon_r=20$. The independent survey also includes SnSe$_2$ at $3.5^\circ$ and $\varepsilon_r=7.5$, which is unresolved here.}
\label{tab:near_ideal}
\begingroup
\small
\renewcommand{\arraystretch}{1.10}
\begin{tabular*}{\textwidth}{@{\extracolsep{\fill}}lccccrrrrl@{}}
\toprule
Model & $\theta$ & $\nu$ & $\varepsilon_r$ & $T$ & $\sigma_\Omega$ & $W$ & $\Delta$ & $W/\Delta$ & Indep. \\
\midrule
MoTe$_2$~\cite{wang2024mote2_fci} & $3.75^\circ$ & $-1$ & 15 & 0.100 & 0.21 & 2.00 & 37.1 & 0.05 & same \\
MoTe$_2$~\cite{reddy2023fqah_tmd} & $2.0^\circ$ & $-1$ & 20 & 0.049 & 0.14 & 1.46 & 12.2 & 0.12 & same \\
\addlinespace[3pt]
WSe$_2$~\cite{devakul2021magic_tmd} & $1.75^\circ$ & $-1$ & 15 & 0.040 & 0.10 & 0.65 & 17.3 & 0.04 & same \\
WSe$_2$~\cite{devakul2021magic_tmd} & $1.75^\circ$ & $-1$ & 20 & 0.042 & 0.07 & 1.13 & 14.3 & 0.08 & same \\
WSe$_2$~\cite{devakul2021magic_tmd} & $2.0^\circ$ & $-1$ & 10 & 0.074 & 0.13 & 4.50 & 27.0 & 0.17 & same \\
WSe$_2$~\cite{devakul2021magic_tmd} & $2.0^\circ$ & $-1$ & 15 & 0.080 & 0.17 & 4.65 & 19.8 & 0.23 & same \\
WSe$_2$~\cite{devakul2021magic_tmd} & $2.0^\circ$ & $-1$ & 20 & 0.085 & 0.20 & 4.67 & 16.3 & 0.29 & same \\
\addlinespace[3pt]
SnSe$_2$ (AB)~\cite{pi2026gamma_ising} & $3.5^\circ$ & $-1$ & 8.33 & 0.022 & 0.23 & 5.77 & 49.1 & 0.12 & same \\
SnSe$_2$ (AB)~\cite{pi2026gamma_ising} & $3.5^\circ$ & $-1$ & 10 & 0.022 & 0.23 & 4.66 & 43.0 & 0.11 & same \\
SnSe$_2$ (AB)~\cite{pi2026gamma_ising} & $3.5^\circ$ & $-1$ & 12.5 & 0.022 & 0.22 & 3.60 & 37.0 & 0.10 & same \\
SnSe$_2$ (AB)~\cite{pi2026gamma_ising} & $3.5^\circ$ & $-1$ & 15 & 0.023 & 0.21 & 2.93 & 32.9 & 0.09 & same \\
SnSe$_2$ (AB)~\cite{pi2026gamma_ising} & $3.5^\circ$ & $-1$ & 20 & 0.024 & 0.21 & 2.14 & 27.8 & 0.08 & same \\
SnSe$_2$ (AB)~\cite{pi2026gamma_ising} & $3.5^\circ$ & $-1$ & 25 & 0.024 & 0.21 & 1.69 & 24.7 & 0.07 & same \\
\bottomrule
\end{tabular*}
\endgroup
\end{table*}

\begin{table*}[t]
\centering
\caption[Parameter grid of the HF survey]{Parameter grid of the HF survey. The interlayer potential difference $D$ is applied as $\pm D/2$ on the two layers. SOC denotes spin-orbit coupling. Twist-angle ranges have a spacing of $0.25^\circ$. The MoTe$_2$ and ZrS$_2$ ranges also include $3.89^\circ$, and the SnSe$_2$ range includes $4.41^\circ$. Two of the MoTe$_2$ sets~\cite{jia2024mfci1} are computed only at $3.0^\circ$, $3.5^\circ$, $3.89^\circ$ and $4.25^\circ$. Each high-throughput $K$-valley set is computed at one filling, negative for valence bands and positive for conduction bands. The ten permittivities of the $\Gamma$-valley sets at $D=0$ are 4.17, 5, 6.25, 7.5, 8.33, 10, 12.5, 15, 20 and 25. The rows with $D>0$ use the same three $\Gamma$-valley sets as those with $D=0$. All points use a $12\times12$ mesh and $d=20$~nm.}
\label{tab:survey_grid}
\begingroup
\small
\renewcommand{\arraystretch}{1.10}
\begin{tabular*}{\textwidth}{@{\extracolsep{\fill}}lcllccr@{}}
\toprule
Models & Sets & $\theta$ & $\varepsilon_r$ & $D$ (meV) & $\nu$ & Points \\
\midrule
$K$ valley, with SOC~\cite{nakatsuji2025highthroughput} & 35 & $1.5$--$5.0^\circ$ & 5, 7.5, 10, 15, 20 & 0 & $-1$ or $+1$ & 2,625 \\
$K$ valley, without SOC~\cite{nakatsuji2025highthroughput} & 22 & $1.5$--$5.0^\circ$ & 5, 7.5, 10, 15, 20 & 0 & $-2$ or $+2$ & 1,650 \\
MoTe$_2$~\cite{wang2024mote2_fci,reddy2023fqah_tmd,wu2019tmd_topological,jia2024mfci1} & 5 & $2.0$--$5.0^\circ$ & 5, 7.5, 10, 15, 20 & 0 & $-1$ & 250 \\
WSe$_2$~\cite{devakul2021magic_tmd} & 1 & $1.0$--$3.5^\circ$ & 5, 7.5, 10, 15, 20 & 0 & $-1$ & 55 \\
\addlinespace[3pt]
ZrS$_2$ (AA, AB)~\cite{pi2026gamma_ising} & 2 & $2.5$--$6.0^\circ$ & 4.17--25 (ten values) & 0 & $-1$, $-2$ & 640 \\
SnSe$_2$ (AB)~\cite{pi2026gamma_ising} & 1 & $3.0$--$6.0^\circ$ & 4.17--25 (ten values) & 0 & $-1$, $-2$ & 280 \\
ZrS$_2$ (AA, AB), $D>0$ & & $3.0^\circ$, $3.89^\circ$, $4.0^\circ$, $5.0^\circ$ & 5, 6.25, 10, 15 & 5, 10, 20, 40 & $-1$, $-2$ & 256 \\
SnSe$_2$ (AB), $D>0$ & & $3.0^\circ$, $4.0^\circ$, $4.41^\circ$, $5.0^\circ$ & 5, 6.25, 10, 15 & 5, 10, 20, 40 & $-1$, $-2$ & 128 \\
\midrule
Total & 66 & & & & & 5,884 \\
\bottomrule
\end{tabular*}
\endgroup
\end{table*}

\subsection{Automated survey of moir\'e materials}
\label{app:screening}

The catalog contains 192 parameter sets for 117 materials. The survey spans the 66 sets for 50 materials retained by the single-particle screening (Sec.~\ref{sec:scan}), with twist angle, filling, displacement field and screening varied on the grids in Tab.~\ref{tab:survey_grid}. These sets include literature models for MoTe$_2$ and WSe$_2$, high-throughput $K$-valley models~\cite{nakatsuji2025highthroughput} and Ising $\Gamma$-valley models~\cite{pi2026gamma_ising}. The $M$-valley models~\cite{calugaru2025mpoint} and the $\Gamma$-valley models without Ising spin-orbit coupling~\cite{angeli2021gamma_valley} are not included; the independent survey finds no QAH ground state in them.

Changing the continuum Hamiltonian changes the Bloch states and hence the matrix elements of the projected interaction. Each program checks the non-interacting spectrum and Chern numbers against the reference model and constructs the form factors [Eq.~(\ref{eq:app_formfactor})]. These determine the Hartree and Fock kernels (Appendix~\ref{app:projected}). The same self-consistency routines then compare competing states at each parameter point. The saved HF wavefunctions and form factors allow us to compare the geometry of the resulting bands across materials.

Claude Opus~4.8 wrote four HF programs within SMART: two for the $K$-valley models, with and without spin-orbit coupling, and two for the $\Gamma$-valley models with Ising spin-orbit coupling, one of them specific to AB-stacked SnSe$_2$. Each was written from the model specification, the projected-HF skill and the workflow rules. A program enters the survey only after it passes the acceptance tests at 4 to 18 representative points. Each program stores the converged HF eigenvectors and the overlaps of Bloch states at neighboring momenta, from which we compute the Chern number, $\Delta$, $W$, $T$ and $\sigma_\Omega$ separately. The programs use translation-invariant initial states. We therefore omit from the result counts and from the comparison of the two surveys the 35 literature points at which the independent survey finds intervalley-coherent order in a $\sqrt{3}\times\sqrt{3}$ or $2\times2$ cell.

\subsection{Selection of near-ideal bands}
\label{app:near_ideal}

Of the 3,817 resolved HF ground states in the survey, 660 exhibit QAH order. At another 184 points the lowest state found is QAH but unresolved. Each point in Fig.~\ref{fig:ideal_bands}(a,b) represents one resolved parameter choice. We apply the three cutoffs of Sec.~\ref{sec:scan} to the same carrier band on the $12\times12$ mesh.
Thirteen points lie in both shaded regions and are listed in Table~\ref{tab:near_ideal}.
The six SnSe$_2$ entries all occur at $3.5^\circ$.

For AB-stacked SnSe$_2$ at $\nu=-1$, the neighboring angle $3.75^\circ$ illustrates why the three criteria matter. At seven permittivities from 7.5 to 25, $T$ remains below $0.1$ [Fig.~\ref{fig:ideal_bands}(c)], but $\sigma_\Omega=0.44$--$0.45$ and $W/\Delta=0.32$--$0.34$ both exceed $0.3$. A scan based solely on the trace condition would therefore retain both angles.

\begin{table*}[t]
\centering
\caption[Band projection and competing states in five K-valley systems]{Spin-degenerate $K$-valley examples at $\varepsilon_r=10$. $(C_1,C_2)$ are the Chern numbers of the two active non-interacting bands. The subscript on the HF gap $\Delta$ counts bands per flavor. The last column gives the lowest competitor and its energy above the ground state in meV per moir\'e cell. IVC denotes uniform intervalley coherence and $\sqrt{3}$ a $\sqrt{3}\times\sqrt{3}$ spin-density order. The SMART survey reproduces the $12\times12$ states; the $18\times18$ gaps and the competitors are from the independent survey.}
\label{tab:c2_states}
\begingroup
\small
\renewcommand{\arraystretch}{1.10}
\begin{tabular*}{\textwidth}{@{\extracolsep{\fill}}lccccccc@{}}
\toprule
& & & & $18\times18$ & \multicolumn{3}{c}{$12\times12$} \\
\cmidrule(lr){5-5}\cmidrule(l){6-8}
Set & $\theta$ & $\nu$ & $(C_1,C_2)$ & $\Delta_2$ (meV) & $\Delta_4$ (meV) & $W/\Delta_4$ & Competitor \\
\midrule
MoOS (E/Mz)       & $1.75^\circ$ & $+2$ & $(1,1)$  & 38.9 & 15.0 & 1.70 & IVC, 2.05 \\
TiBrCl (E/Mz)     & $1.50^\circ$ & $-2$ & $(0,-2)$ & 34.0 & 11.2 & 1.78 & $\sqrt3$, 0.003 \\
TiCl$_2$ (E/Mz)   & $1.50^\circ$ & $-2$ & $(0,-2)$ & 28.7 & 8.5  & 2.70 & IVC, 2.94 \\
WOS (E/Mz)        & $1.50^\circ$ & $+2$ & $(0,2)$  & 37.7 & 14.4 & 1.57 & IVC, 2.50 \\
WOS (Mz/E)        & $1.50^\circ$ & $+2$ & $(1,1)$  & 31.6 & 13.0 & 1.59 & $\sqrt3$, 0.05 \\
\bottomrule
\end{tabular*}
\endgroup
\end{table*}

\begin{figure*}[t]
\centering
\includegraphics[width=\linewidth]{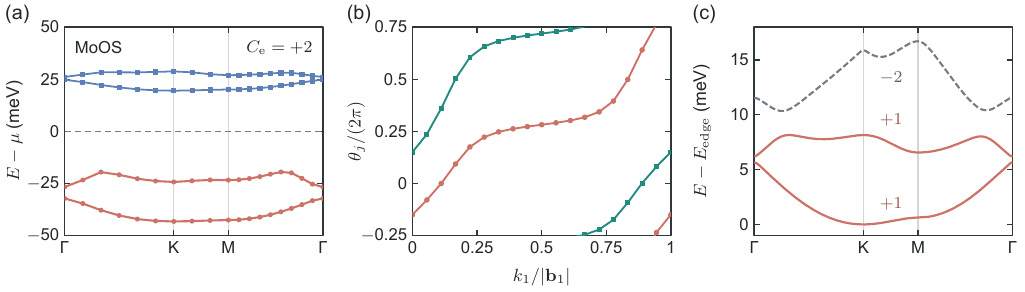}
\caption[Band topology in twisted MoOS]{Twisted MoOS (E/Mz) at $\theta=1.75^\circ$, $\nu=+2$ and $\varepsilon_r=10$. The HF calculation uses an $18\times18$ mesh and two bands per flavor. (a) The two occupied HF bands belong to one flavor (red circles). The other three flavors are degenerate (blue squares). (b) The two Wilson-loop phases, shown modulo $2\pi$, each wind once, giving $C_{\mathrm e}=+2$. (c) Non-interacting bands relative to the band edge, labeled by Chern number. Red denotes the two active bands and gray the next band.}
\label{fig:c2_states}
\end{figure*}

\subsection{Checks on the candidate states}
\label{app:survey_checks}

\textit{Momentum mesh.} For SnSe$_2$ at $3.5^\circ$ and $\varepsilon_r=10$, we repeated the calculation on an $18\times18$ mesh with four bands per spin. Eight of eleven starts gave the QAH state in Fig.~\ref{fig:ideal_bands}(d,e); the other three converge 15.6--16.1~meV per moir\'e cell higher. The trace violation changes from 0.022 to 0.030, while $\sigma_\Omega$ and $W/\Delta$ remain close to 0.23 and 0.11. The classification is unchanged on these two meshes. The continuum parameters are extrapolated from a fit at $4.41^\circ$~\cite{pi2026gamma_ising}.

\textit{Independent survey.}
Claude Opus~5.5 carried out the independent survey with a separate HF code that iterates longer from each initial state. The SMART programs had no access to this code or its results. Of the 5,884 parameter points, we exclude the 35 at which the independent survey finds a translation-symmetry-breaking ground state (Appendix~\ref{app:screening}). Two more have no SMART result because their jobs reached the run-time limit on the computing cluster: TiClF at $4.75^\circ$ and $\varepsilon_r=7.5$, and WOSe at $1.5^\circ$ and $\varepsilon_r=5$, both in E/Mz stacking. The two surveys share the remaining 5,847 points and agree in energy to $10^{-3}$~meV per moir\'e cell at 4,171 of them.
A point is resolved when at least one initial state has converged and every unconverged one lies higher in energy by more than ten times the larger of the energy tolerance and its own last energy change. An unconverged state whose energy has settled at the converged minimum is also allowed. This criterion covers only the initial states that were tried. The SMART programs stop after 300 iterations, which leaves 2,030 of these points unresolved. The independent survey finds a lower state at 8.6\% of the resolved points and at 21.3\% of the unresolved points. The QAH assignment differs at 171 points. In CrTe$_2$ at $2.75^\circ$ and $\varepsilon_r=15$, the SMART survey finds a $C=0$ insulator 1.24~meV below the QAH state of the independent survey. In strongly coupled SnSe$_2$ ($\varepsilon_r\le5$, $\theta=3.0$--$3.25^\circ$), the SMART QAH states lie 6.7--9.0~meV above $C=0$ states of the independent survey.

\textit{Model choices.} Comparing phase boundaries requires fixing both the active band window and the density subtracted in the interaction kernels (Appendix~\ref{app:projected}).

\subsection{Spin-degenerate \texorpdfstring{$K$}{K}-valley systems}
\label{app:c2}

Table~\ref{tab:c2_states} lists five spin-degenerate $K$-valley examples from Ref.~\cite{nakatsuji2025highthroughput}. Both carriers select the same spin and valley. Both active bands of that flavor are filled in MoOS and WOS and empty in TiBrCl and TiCl$_2$. The associated carrier Chern number is $C_1+C_2$. In all five cases $|C|=2$ is therefore the total of two bands that are filled or emptied together.

We form the Wilson loop from the unitary polar factors of neighboring Bloch-state overlaps. Its net winding has magnitude two in all five cases, consistent with the Berry curvature summed over plaquettes. Figure~\ref{fig:c2_states} shows MoOS.

The two-band calculation on the $18\times18$ mesh and the four-band calculation on the $12\times12$ mesh both yield $|C|=2$ in all five cases. In MoOS and WOS (Mz/E), each of the two HF bands has $C=1$. In TiBrCl and WOS (E/Mz), one band has $|C|=2$ and the other has $C=0$. In TiCl$_2$ the two bands nearly touch, and only their total Chern number is well defined.
In the four-band calculation the third band of the polarized flavor sets the gap, which is smaller than the carrier bandwidth in every case. The mesh and projection window change together, so the difference in gaps cannot be attributed to the window alone. In MoOS, TiCl$_2$, and WOS (Mz/E), the four-band window still overlaps the fifth band, leaving the gap unconverged with respect to the number of bands.

\FloatBarrier
\bibliography{refs}

\end{document}